\documentclass[journal]{IEEEtran}
\usepackage[T1]{fontenc}
\usepackage[numbers,sort&compress]{natbib}
\usepackage{amsmath}
\usepackage{amssymb}
\usepackage{booktabs}
\usepackage{graphicx}
\usepackage{url}
\usepackage{xcolor}
\usepackage{array}
\usepackage{ragged2e}
\usepackage{float}
\usepackage{placeins}
\usepackage{dblfloatfix}
\usepackage{hyperref}
\AtBeginEnvironment{itemize}{\setlength{\itemsep}{1pt}\setlength{\parskip}{0pt}\setlength{\parsep}{0pt}}
\newenvironment{keywords}{\begin{IEEEkeywords}}{\end{IEEEkeywords}}

\newtheorem{proposition}{Proposition}
\newtheorem{lemma}{Lemma}
\newtheorem{corollary}{Corollary}
\renewcommand{\IEEEQED}{\IEEEQEDopen}
\newcommand{\tighterparagraph}{\looseness=-1\relax}

\hypersetup{
  hidelinks,
  pdftitle={Identifiability of Policy-Change Attribution from Endpoint Logs of First-Match Firewalls},
  pdfsubject={Identifiability of policy-change attribution from endpoint logs of first-match firewalls},
}

\begin{document}
\title{Identifiability of Policy-Change Attribution from Endpoint Logs of First-Match Firewalls}

\author{{\"O}zkan Canay, Cem {\"O}zkurt, and Fatmir Garri%
\thanks{{\"O}zkan Canay (Corresponding author) and Cem {\"O}zkurt are with the Faculty of Computer and Information Sciences, Sakarya University, Sakarya 54050, T{\"u}rkiye (e-mail: canay@sakarya.edu.tr, cemozkurt@sakarya.edu.tr).}%
\thanks{Fatmir Garri is with the Department of Information Technology, Sakarya University of Applied Sciences, Sakarya 54050, T{\"u}rkiye (e-mail: fatmirgarri@subu.edu.tr).}%
}

\maketitle
\hypersetup{pdfauthor={}}

\begin{abstract}
Firewall logs can record the action and deciding rule before and after a policy change committed at once, but not intermediate policies with only some edits applied. Attributing a fixed model's error change to individual edits depends on what endpoint logs identify, which this paper characterizes for first-match rule lists under commuting single-slot mutations. A symbolic evaluator reads the endpoint log, change grammar, traffic weights and model predictions. It brackets every coalition risk through a status and an action channel, identifying it when neither is open. Where the grammar realizes every assignment the evaluator leaves open, as unconstrained-region grammars do, non-identification occurs exactly at open channels, and under a rank condition Shapley values are identified exactly when all coalition risks are. Predictions frozen before the census held over 60.2 million stratum-world evaluations of three larger grammars, with no census criterion violated, negative controls detecting planted violations and an independent verifier agreeing. Exact grammar realizability narrowed share bounds materially beyond a cellwise first-match box in 28\% to 46\% of problems, below the prespecified 50\%. Standard incomplete-game completion classes, applied to the centered risk game, were infeasible on 46\% to 91\% of them. On a controlled benchmark, a log-only estimator and two tuned tree ensembles failed the locked attribution gates, and a prespecified test did not show the predicted link between rule overlap and error. The setting is synthetic grammars with complete, noise-free endpoint logs; a motivating enterprise audit whose logs lacked rule identifiers in 90.5\% of records lies outside it.
\end{abstract}


\section{Introduction}
\label{sec:introduction}

Enterprise firewall rule bases change over time, and a change can alter the enforcement outcomes that downstream analytics learn from. Firewall enforcement actions follow the configured rules and security policies~\cite{refNGFWImplementation}, and data sets whose labels come from intrusion detection systems or traffic filters inherit their decisions and errors~\cite{refRing2019}. A model that reconstructs enforcement actions from threat logs therefore inherits the policy that produced its labels, so a rule edit can change the model's error without any change in the model itself. An analyst who reviews such a change needs to know which edits caused it. When the rule sets before and after the change are available, change-impact analysis computes the exact semantic impact of each rule change~\cite{refLiu2012ChangeImpact}, and structural testing can exercise the rules of the changed policy directly~\cite{refHwang2012Structural}. Log-based policy analysis addresses the complementary situation in which configuration histories are missing and only enforcement records remain~\cite{xiang2019pdiff,cotrini2018rhapsody}.

A leakage-aware audit of 177,156 threat-log records from one enterprise firewall illustrates that situation (Section~\ref{sec:case}). An action model trained on the export reconstructed familiar actions well but weakened under chronological ordering and in held-out rule contexts, and the export itself carried a single policy state, no executable rule versions, and no rule identifier in 90.5\% of its records. Attributing a later change in such a model's error to individual policy mutations would therefore rest on what logs of this kind can identify, which is a property of the observation channel rather than of any particular estimator.

Shapley change attribution supplies a standard estimand for this question by assigning a change in a fixed model's performance to the mechanisms whose coalitions shifted~\cite{budhathoki2021distributionChange,zhang2023modelFail}. Estimators that remain consistent when some of their nuisance models are misspecified estimate such attributions from samples~\cite{quintasMartinez2024multiplyRobust}, but every method of this family needs the coalition quantities or a causal factorization that identifies them. Identifiability results for interventional Shapley values make the requirement explicit. Do-Shapley values are identifiable when every coalition query is identified~\cite{jung2022doInterventions}, identifiability of the singleton interventional queries suffices~\cite{witter2026exactDoShapley}, and tight bounds are available over all models compatible with a causal diagram and the data~\cite{lee2026improvingCausal}. These results assume a known causal graph, and the identification results also a positive data distribution; neither assumption describes a deterministic rule list observed only at its endpoints.

Firewall analysis and cooperative game theory each supply part of the missing structure. Rule-anomaly taxonomies define shadowing, in which a higher-priority rule with a different action matches every packet that a lower-priority rule would match~\cite{alshaer2004modeling}. Test-packet generation and structural testing treat rules hidden in this way as unreachable from outside the device~\cite{zeng2012atpg,refHwang2012Structural}, and Wall-PROV observes that shadowed rules leave no trace in the logs and detects them by matching the logs against the complete rule file~\cite{farooq2026wallprov}. Research on incomplete cooperative games studies games in which only some coalition values are known, with completion classes, value ranges and query selection~\cite{masuya2016partially,cerny2024positivity,cerny2024playerCentered,uradnik2024optimismBias}. Their bounds assume structural classes such as superadditivity, supermodularity or monotonicity, and the fit of these classes to games generated by rule lists is an empirical question.

Within the literature searched for this study, no work characterizes which mutation-coalition risks first-match endpoint logs fix. A complete firewall log records, for each traffic class, the action and the deciding rule of the policy before and after a change; when the change takes effect in one commit, the log does not record the intermediate policies in which only some of the mutations are applied. Even such complete records can leave an attribution open; Section~\ref{sec:results} exhibits two changes of a small grammar that leave identical endpoint logs yet differ so much in their shares that any single attribution errs by at least 0.4 in total variation on one of them. The open question is when such endpoint records determine the coalition risks, and through them the Shapley values and shares, and which additional measurements resolve the coalition risks when they do not. Benchmark failures of particular estimators cannot settle this question, because the failure of one estimator does not show that every estimator must fail.

This paper answers the question for first-match rule lists changed by commuting single-slot mutations. A symbolic evaluator tracks, from the endpoint log and the change grammar, without any intermediate policy, which rule versions are known to match, known not to match, or unknown at each header cell. Proposition~\ref{prop:main} shows that the evaluator brackets every coalition risk through two channels and identifies the risk when neither channel is open. The proposition also characterizes non-identification exactly for grammars that realize every assignment that the evaluator leaves open and shows that, under a rank condition, the Shapley values are identified exactly when every coalition risk is. The evaluator's predictions were frozen before the census of three larger grammars, and matched completion baselines and benchmark estimators bound what the characterization adds. Three research questions organize the evidence.

\noindent\textit{RQ1.} Which coalition risks, Shapley values and shares do complete endpoint logs identify when a first-match rule list is changed by commuting single-slot mutations, and when is non-identification exact?

\noindent\textit{RQ2.} Do the evaluator's predictions, frozen before the census, hold in larger grammars?

\noindent\textit{RQ3.} How much do exact grammar realizability and standard completions narrow the attribution bounds beyond the cellwise box, and do stronger log-only learners or rule overlap change the benchmark's attribution verdicts?

The contributions are tied to the evidence each claim requires:
\begin{itemize}
    \item \textit{A shadow-exposure characterization of identification:} For first-match rule lists changed by commuting single-slot mutations and observed through complete endpoint logs, a symbolic evaluator reads only the log, the grammar specification, the traffic weights and the model's predictions. It brackets every coalition risk through two channels, status and action, and identifies the risk when neither channel is open. When the grammar realizes every assignment that the evaluator leaves open, non-identification is characterized exactly, and under a rank condition the Shapley values are identified exactly when every coalition risk is.
    \item \textit{A prospectively locked check of the characterization and its implementation:} Predicted identified risks, intervals and resolving sets were frozen before the census of three larger grammars. Every prespecified census criterion held with zero violations, including the exactness direction in an unconstrained-region grammar, the negative controls detected their planted violations, and an independently implemented verifier reproduced every criterion count.
    \item \textit{Matched baselines that bound the claim:} Exact grammar realizability narrowed the share bounds materially beyond a cellwise first-match box in 28\% to 46\% of the analyzed problems, below the prespecified one half. Standard completion classes for incomplete cooperative games, applied to the centered risk game, were infeasible on 46\% to 91\% of them. On the Counterfactual Policy-Mutation Benchmark, two tuned tree ensembles failed the same locked attribution gates as the log-only estimator, and a prespecified analysis did not show the predicted link between rule overlap and estimator error.
\end{itemize}

Several assumptions bound the scope of the characterization and of the tests reported here. The grammars are synthetic and small, the kinds and ranks of the edits are known while their match conditions are not, the change takes effect in one commit, the endpoint logs are complete and noise-free with stable winner identities, and the loss is the 0-1 disagreement between a fixed model and the policy. Real logs violate the completeness assumption, as the enterprise case shows, so the characterization states what complete logs could identify rather than what deployed logs do identify. The controlled benchmark and the enterprise audit remain separate evidence lines with their own limits.

The remaining sections follow the order of the evidence. Section~\ref{sec:related} positions the work against firewall policy analysis, change attribution and incomplete games, Section~\ref{sec:case} summarizes the motivating enterprise audit, Section~\ref{sec:model} defines the model, states the characterization and gives its proofs, Section~\ref{sec:design} specifies the prospectively locked tests, Section~\ref{sec:results} reports them, and Sections~\ref{sec:discussion} and~\ref{sec:conclusion} interpret the results and their limits.

\FloatBarrier
\section{Related Work}
\label{sec:related}

Work relevant to log-only attribution of policy changes spans firewall policy analysis, log-based policy inference, attribution of distribution and performance changes, identifiability of Shapley quantities, and incomplete cooperative games. Twelve of the closest studies are positioned in Table~\ref{tab:closest-work} by the object they analyze, by what they identify, bound or test, and by their relation to the present characterization. Journal studies from 2022 to 2026 in the neighboring lines of firewall policy and log analysis, explanation of security models, incomplete games and validity are summarized in Table~\ref{tab:recent-studies}. The subsections below synthesize each family and state the boundary that it places on the claims of this paper.

\begin{table*}[t]
\centering
\caption{Closest prior work on firewall policy analysis, change attribution, identifiability and incomplete games.}
\label{tab:closest-work}
\footnotesize
\begin{tabular*}{\textwidth}{@{\extracolsep{\fill}}>{\raggedright\arraybackslash\setlength{\parindent}{0pt}}p{2.1cm}>{\raggedright\arraybackslash\setlength{\parindent}{0pt}}p{3.3cm}>{\raggedright\arraybackslash\setlength{\parindent}{0pt}}p{4.6cm}>{\raggedright\arraybackslash\setlength{\parindent}{0pt}}p{5.7cm}@{}}
\toprule
Study & Object and data & Identified, bounded or tested & Relation to this paper \\
\midrule
Al-Shaer and Hamed~\cite{alshaer2004modeling} & Ordered firewall rule lists & Anomaly taxonomy including shadowing, discovered from the rule set & Defines shadowing; analyzes configurations, not logs or attribution. \\
Zeng et al.~\cite{zeng2012atpg} & Network device configurations & Test packets that exercise every reachable rule end to end & A rule hidden behind higher-priority rules yields no end-to-end evidence. \\
Hwang et al.~\cite{refHwang2012Structural} & Firewall policies & Structural coverage and mutation testing & Equivalent mutants cannot be killed and shadowed rules are never evaluated; no error attribution. \\
Liu~\cite{refLiu2012ChangeImpact} & Two policy versions & Exact semantic impact of one rule change at a time & The reference when both rule sets are available. \\
Xiang et al.~\cite{xiang2019pdiff} & Timestamped access logs & Policy changes and single root-cause rule changes & Log-only change analysis that uses the stream between changes, not endpoint attribution. \\
Farooq et al.~\cite{farooq2026wallprov} & Rule file plus allow and block logs & Shadowing and related conflicts via provenance & Notes that shadowed rules leave no log trace; needs the rule file. \\
Zhang et al.~\cite{zhang2023modelFail} & Model performance under shift & Shapley attribution of a performance change & Same estimand family; coalition values are reweighted from the two endpoint samples. \\
Quintas-Martinez et al.~\cite{quintasMartinez2024multiplyRobust} & Causal change functionals & Identification and estimation that tolerate some misspecified nuisance models & Identification needs a factorization and overlap. \\
Jung et al.~\cite{jung2022doInterventions} & Interventional games on causal graphs & Identifiability of do-Shapley values through coalition queries & Coalition-level identification governs attribution; positive data assumed. \\
Witter et al.~\cite{witter2026exactDoShapley} & Interventional games on causal graphs & Identifiability from singleton queries & Assumes a causal graph and positive data; with mutation indicators as variables, endpoint logs put no mass on intermediate coalitions. \\
Lee et al.~\cite{lee2026improvingCausal} & Counterfactual Shapley values & Tight bounds over all compatible models & Compatible-model bounds are prior art; grammar realizability is the tested addition. \\
\'{U}radn\'{i}k et al.~\cite{uradnik2024optimismBias} & Incomplete cooperative games & Query selection under superadditive completion & Completion classes, applied to the centered risk game, are tested here and are often infeasible on rule-list problems. \\
\bottomrule
\end{tabular*}
\end{table*}

The studies in Table~\ref{tab:closest-work} supply either the structure of the observation, such as shadowing, testing and logs, or the attribution estimand and its identification, but none supplies both. The configuration-based and testing studies explain why a shadowed rule leaves no evidence, the attribution and identifiability studies explain what an attribution needs, and the incomplete-game studies offer bounds for missing coalition values. The characterization of Section~\ref{sec:model} combines the first-match structure with the coalition estimand, and the matched baselines of Section~\ref{sec:design} test the completion bounds on the games that rule lists generate. Its closest formal relative is the compatible-model bound of Lee et al.~\cite{lee2026improvingCausal}, which bounds Shapley values over all causal models consistent with a diagram and the data, whereas the characterization derives its intervals from first-match semantics and states when they collapse to points.

\begin{table*}[t]
\centering
\caption{Journal studies from 2022 to 2026 in the research lines neighboring this paper.}
\label{tab:recent-studies}
\footnotesize
\begin{tabular*}{\textwidth}{@{\extracolsep{\fill}}>{\raggedright\arraybackslash\setlength{\parindent}{0pt}}p{2.3cm}>{\raggedright\arraybackslash\setlength{\parindent}{0pt}}p{3.4cm}>{\raggedright\arraybackslash\setlength{\parindent}{0pt}}p{3.6cm}>{\raggedright\arraybackslash\setlength{\parindent}{0pt}}p{3.5cm}>{\raggedright\arraybackslash\setlength{\parindent}{0pt}}p{3.6cm}@{}}
\toprule
Study & Data and task & Method and comparison & Evidence and finding & Gap for this paper \\
\midrule
Moila and Velempini, 2026~\cite{refMoila2026} & Threat-intelligence text and CSE-CIC-IDS2018 flows; malware detection & TF-IDF features with random-forest and logistic-regression soft voting against five single learners & Accuracy of 95\% and 98\% on the two data sets & Designed for next-generation firewalls, but no firewall logs or policy changes \\
Yakubu et al., 2026~\cite{refYakubu2026} & Network flows; denial-of-service detection & Automated pipeline search with SHAP explanations & Detection with SHAP-based interpretation of the selected model & Explains a fixed detector; no policy-conditioned labels or changes \\
Dong et al., 2026~\cite{refDong2026} & UNSW-NB15, CICIDS2017 and N-BaIoT; IoT multi-class detection & NGBoost with SHAP and uncertainty analysis against mainstream baselines & Better detection performance and interpretability than the baselines & Feature-level explanations; no attribution of an error change \\
\v{C}ern\'{y}, 2025~\cite{cerny2025newValue} & Incomplete games on intersection-closed systems; theory and random games & A uniform-dividend value compared with two existing values & Proofs of uniqueness and axiomatizations & Fixes one completion; does not ask which completions a rule list permits \\
Fathima et al., 2025~\cite{refFathima2025Drift} & Five intrusion benchmarks as task-incremental streams; data drift & Task-aware memory replay against five replay baselines & PR-AUC across tasks; a significant gain over random replay on one task & Adapts detectors to drift; does not attribute an error change to its causes \\
Mondragon et al., 2025~\cite{refMondragon2025} & Fourteen flow-based intrusion data sets; multi-class detection & Benchmark of seven open deep and ensemble methods & Macro-F1 ranks; a deep model first, a boosted-tree ensemble close behind & Compares learners on fixed data; no policy changes \\
\v{C}ern\'{y} et al., 2024~\cite{cerny2024positivity} & Incomplete cooperative games; theory & Certificates and extreme games for positive and convex extensions & Proofs; positive extendability characterized, symmetric convex extensions described & Structural classes that rule-list games often violate (Section~\ref{sec:results}) \\
Komadina et al., 2024~\cite{refKomadina2024} & Firewall logs of an industrial control network with injected synthetic attacks & Thirteen unsupervised against thirteen supervised detectors & Best F1 of 0.965 with kernel naive Bayes & Logs of one policy state; anomaly detection, not attribution \\
Arreche et al., 2024~\cite{refArreche2024} & Three intrusion data sets and seven models & SHAP and LIME evaluated with six metrics & Strengths and limits of black-box explanations for intrusion detection & Explanations of fixed models; no policy edits \\
Andalib and Babamir, 2023~\cite{refAndalib2023} & About 1000 GB of real distributed-firewall logs; policy anomalies & Clustering, feature selection and a voting ensemble against three detectors & Mean accuracy and precision of 97\% & Links anomalies to the admitting rules; no attribution of a model's error change \\
Bringhenti et al., 2023~\cite{refBringhenti2023} & Administrator-written firewall rule policies & Automatic resolution of sub-optimizations and administrator queries for conflicts & Use cases show applicability and optimization & Requires the rule set; no logs or attribution \\
Lin and Yao, 2022~\cite{refLinYao2022} & First-match packet-filter rule policies in simulation & Asymmetric double decision tree against other decision-tree algorithms & About 33\% faster complete detection & Requires the rule set; no logs or attribution \\
\bottomrule
\end{tabular*}
\par\smallskip
\noindent\begin{minipage}{\textwidth}
\noindent\footnotesize\itshape\justifying Notes. TF-IDF denotes term frequency-inverse document frequency, IoT the Internet of Things and PR-AUC the area under the precision-recall curve. SHAP and LIME denote SHapley Additive exPlanations and Local Interpretable Model-agnostic Explanations.
\end{minipage}
\end{table*}

Recent journal studies, summarized in Table~\ref{tab:recent-studies}, show where the neighboring lines currently stand. The firewall and intrusion-detection studies detect attacks or anomalies on fixed data and explain or adapt individual detectors, the policy-analysis studies detect or resolve rule anomalies from rule sets or logs, and the incomplete-game studies characterize extensions and values under assumed structural classes. None of them attributes a fixed model's error change to policy edits, and none asks which coalition values endpoint logs determine.

\subsection{Rule Anomalies, Shadowing and Policy Testing}

Firewall policy analysis has long treated rule interaction as a source of misconfiguration. Al-Shaer and Hamed classify the anomalies that arise between rules of an ordered list, including shadowing, correlation, generalization and redundancy, and discover them from the rule set~\cite{alshaer2004modeling}. A rule is shadowed in that taxonomy when a higher-priority rule with a different action matches every packet that it would match, so that the lower rule never takes effect. Later work detects such anomalies with decision-tree formulations~\cite{refLinYao2022}, resolves them with assistance to the administrator~\cite{refBringhenti2023}, and analyzes the logs of distributed firewalls for policy anomalies~\cite{refAndalib2023}. The configuration-based methods among them take the rule set as input and reason about all packets symbolically, so they detect a shadowed rule without observing any traffic.

Research on policy testing turns shadowing into an observational statement, because a rule that no packet reaches first cannot be exercised from outside the device. Automatic test packet generation computes, from device configurations, packets that exercise every rule that some packet can reach end to end~\cite{zeng2012atpg}, so a rule that every packet reaches only after a higher-priority match produces no end-to-end evidence of its own. Structural testing of firewall policies measures rule coverage and generates mutants, and its authors note that equivalent mutants cannot be killed by any test and that completely shadowed rules are never evaluated~\cite{refHwang2012Structural}, so a mutation confined to a completely shadowed rule yields a mutant that no test can kill. Change-impact analysis computes the exact semantic difference between two versions of a policy when both are available~\cite{refLiu2012ChangeImpact}. Wall-PROV states that shadowed rules leave no trace in the logs and detects shadowing, redundancy, correlation and generalization conflicts by combining the complete rule file with allow and block logs~\cite{farooq2026wallprov}. The observability half of the present setting, namely that a rule version hidden behind a higher-priority rule leaves no endpoint evidence where it is hidden, therefore belongs to this prior work. None of these studies attributes a fixed model's error change to several commuting mutations when only endpoint logs are available.

\subsection{Log-Based Policy Inference and Firewall-Log Learning}

Without policy versions, log-based policy analysis works from the enforcement records alone. P-DIFF learns a time-changing decision tree from timestamped access logs, including an iptables firewall log, detects policy changes and traces a permitted access back to a single root-cause rule change~\cite{xiang2019pdiff}; it also shows that aggregate allow and deny statistics cannot separate one changed rule from several. Rhapsody mines attribute-based access-control rules from sparse logs~\cite{cotrini2018rhapsody}. Both methods rely on the decisions recorded between changes and assign single root causes or rules. Neither shares a model's error change among concurrent mutations, and neither asks which quantities the logs leave undetermined.

Supervised learning on firewall logs forms a separate line that motivates the enterprise case. Decision trees, tree ensembles and stacked ensembles classify firewall actions, or allow-versus-block labels derived from them, on the public University of California, Irvine (UCI) Internet Firewall data~\cite{refUCIInternetFirewall2019,refErtam2018} with accuracies of 99\% or higher~\cite{refAlBehadili2021,refAlHaija2021,refRahman2023,refEfeoglu2024,refNoordama2025}, and further studies predict Transmission Control Protocol (TCP) firewall actions and permitted traffic or detect anomalies from firewall logs~\cite{refBairwa2024,refLiWang2022,refKomadina2024}. Next-generation firewall analytics now combine language processing with ensemble learning~\cite{refMoila2026}, and recent intrusion-detection work pairs tree-based models, mostly boosted ensembles, with interpretability analyses~\cite{refHu2026,refKundu2026,refDong2026,refVillafranca2026,refAlfuraih2026,refYakubu2026}. Tree ensembles remain strong learners for tabular security data~\cite{ref55,ref21,refZoppi2024,refMondragon2025}, which is why the benchmark of this paper uses them as matched log-only baselines. These studies reconstruct or predict actions; they do not ask how a model's error change after a policy edit can be attributed to the edits.

\subsection{Change Attribution and Shapley Identifiability}

Shapley values enter security analytics mostly as feature attributions of individual predictions. SHAP (SHapley Additive exPlanations) assigns each input feature a share of a model's output through the Shapley value of cooperative games~\cite{ref8,ref67,refLundberg2018}, LIME (Local Interpretable Model-agnostic Explanations) fits a local surrogate around one instance~\cite{ref6}, and intrusion-detection and alert-triage studies use these methods to inspect detectors and analyst queues~\cite{refLe2022,refArreche2024,refGaspar2024,refKalakoti2025}, while an interpretability guide describes how explanation methods differ in scope, fidelity and stability~\cite{refMolnar2020}. In all of these uses the players are features and the value is a model output, so a feature attribution cannot apportion a change in a model's error to the rule edits that changed its labels. The estimand of this paper keeps the Shapley value but takes rule mutations as players and coalition risks as values, which ties its identification to the observation channel rather than to access to the model.

Change attribution with Shapley values assigns a change in a distribution or in a model's performance to the mechanisms that shifted, building on the Shapley value of cooperative games~\cite{ref67}. Budhathoki et al. attribute distribution changes to changes in causal mechanisms~\cite{budhathoki2021distributionChange}, and Zhang et al. attribute a fixed model's performance change to shifted mechanisms by evaluating the model on hybrid distributions~\cite{zhang2023modelFail}. Quintas-Martinez et al. identify counterfactual change functionals from the two endpoint samples under a known causal ordering, no unobserved confounding and overlap, and derive estimators that stay consistent when some nuisance models are misspecified~\cite{quintasMartinez2024multiplyRobust}. In each of these works the coalition values are computed or estimated from the two endpoint samples through a causal factorization whose mechanisms can be recombined, under support or overlap conditions.

Identifiability of Shapley quantities over interventional games has been studied directly. Jung et al. call do-Shapley values identifiable when every coalition query is identified and give a sufficient graphical criterion for a known semi-Markovian graph with a positive observational distribution~\cite{jung2022doInterventions}, and Witter et al. show that identifiability of the singleton interventional queries suffices~\cite{witter2026exactDoShapley}. Lee et al. show that counterfactual Shapley values are not point-identified from observational and interventional data and compute tight bounds over all models compatible with a causal diagram and the data~\cite{lee2026improvingCausal}. ShapShift reports that a Shapley explanation of a prediction shift cannot be completed when a split node of a tree receives no data~\cite{bewley2026shapshift}. These results establish that coalition-level identification governs attribution and that compatible-model bounds exist; the separation of action, risk, Shapley and share identification is therefore not claimed as new here. They do not cover a deterministic first-match channel observed only through the logs of its two endpoint policies.

\subsection{Incomplete Cooperative Games and Completion Bounds}

The theory of incomplete cooperative games formalizes attribution when only some coalition values are known. Masuya and Inuiguchi study partially defined cooperative games through the lower and upper games that bound their superadditive completions~\cite{masuya2016partially}. \v{C}ern\'{y} et al. characterize when an incomplete game admits a positive extension, with a certificate of non-extendability, and treat convex extensions in the minimal and symmetric cases~\cite{cerny2024positivity}. \v{C}ern\'{y} and Grabisch describe the extension sets and Shapley ranges of games whose known coalitions are all those containing a fixed player~\cite{cerny2024playerCentered}. \'{U}radn\'{i}k et al. select which unknown values to reveal so that the optimism of superadditive completions shrinks, assuming superadditivity and known singletons~\cite{uradnik2024optimismBias}, and point values for incomplete games on intersection-closed systems give single completions~\cite{cerny2025newValue}. The cellwise box of the evaluator plays the role of such lower and upper games for the risks that first-match logs leave open, with bounds derived from the rule structure rather than assumed. The completion classes in these works are a priori assumptions about the game. Whether games generated by rule lists satisfy them, and whether rule-grammar realizability narrows their ranges, are the questions that the matched baselines of this paper measure.

\subsection{Validity in Security Machine Learning}

Security machine learning has a long record of results that do not transfer beyond the evaluated setting. Sommer and Paxson describe the closed-world problem of learning-based intrusion detection~\cite{ref17}, Arp et al. catalog recurring pitfalls such as data snooping, spurious correlations and inappropriate baselines~\cite{refArp2022}, and Pendlebury et al. show that temporally inconsistent splits inflate malware-classifier results~\cite{refPendlebury2019}. Metadata features can contaminate intrusion detectors~\cite{refDhooge2022}, standard feature sets differ in how well they generalize~\cite{refSarhan2022}, leakage is a widespread source of irreproducible results in machine-learning-based science~\cite{refKaufman2012,refKapoor2023}, and drift degrades detectors over time~\cite{refFathima2025Drift}. The enterprise case applies these controls to policy-conditioned labels, and the benchmark tests freeze estimators, thresholds and comparators before their outcomes are seen.

\FloatBarrier
\section{Motivating Case: Enterprise Firewall Audit}
\label{sec:case}

The enterprise audit that motivated this study analyzed Palo Alto threat logs from one perimeter firewall, collected with institutional permission under a data-use agreement. The processed records cover a 6 h 30 min 26 s window on one weekday and contain 177,156 events in five action classes: 2,502 Allow, 10,187 Block, 160,788 Drop, 2,903 Reset-Both and 776 Reset-Server. The same export also underlies a separate study by the authors on log fusion for threat enrichment, currently under review elsewhere, which addresses a different question. The audit reconstructed the logged action from structured context with six tree-based probes and qualified the result through graded feature exclusions, policy-action entropy, model-free lookups, duplicate-aware splits, chronological ordering and held-out rule contexts~\cite{refArp2022,refPendlebury2019,refDhooge2022}. The organization identity, the topology and the raw events remain confidential; the complete protocol, all supporting tables and figures, and the explainability and review-queue diagnostics are reported in the Supplementary Material.

Each successive check of the audit changed the claim that the near-ceiling stratified score could support, and Table~\ref{tab:claim-audit} records these changes together with the audit's findings. Reconstruction of familiar actions was strong, while time ordering and held-out contexts exposed weaker and support-dependent performance.

\begin{table*}[t]
\centering
\caption{Admissible interpretation of near-ceiling random-split performance after each audit check.}
\label{tab:claim-audit}
\footnotesize
\setlength{\tabcolsep}{4pt}
\begin{tabular*}{\textwidth}{@{\extracolsep{\fill}}>{\raggedright\arraybackslash\setlength{\parindent}{0pt}}p{0.216\textwidth}>{\raggedright\arraybackslash\setlength{\parindent}{0pt}}p{0.364\textwidth}>{\raggedright\arraybackslash\setlength{\parindent}{0pt}}p{0.34\textwidth}@{}}
\toprule
Initial observation & Qualifying evidence & Admissible claim \\
\midrule
Core macro-F1 is 0.9984 under stratified holdout. & Entropy and model-free lookups expose strong local action regularity. & High within-trace reconstruction; no attack-detection or algorithmic-superiority claim. \\
Performance remains high after direct-rule exclusion. & Descriptor, minimal-context, feature-group, exact-signature, and near-duplicate checks retain residual predictability. & The result is not solely direct-rule or exact-duplicate lookup; residual policy and topology proxies remain. \\
Chronological 80/20 macro-F1 is 0.8667. & Four rolling-origin folds span 0.8016--0.9844. & Ordering sensitivity is cutpoint-dependent; no longitudinal-stability claim. \\
Seven held-out contexts pool to 0.6631 macro-F1. & One fold removes 91.9\% of Reset-Both support; the support-qualified six-context sensitivity is 0.8672. & The primary result is a joint context and class-support stress, not a pure policy-transfer estimate. \\
Aggregate calibration error is low and queues capture disagreements. & Chronological errors remain highly confident, thresholds are retrospective, and analyst outcomes are absent. & Confidence and queue outputs are offline diagnostics, not operating points or evidence of analyst benefit. \\
\bottomrule
\end{tabular*}
\end{table*}

The same export also shows why attributing a later error change to policy edits is not a question that more data of this kind can answer. It holds one policy state and one device-recorded configuration version, contains no executable rules, and lacks the rule identifier in 90.5\% of its records; all 159,992 records of the packet threat type lack it. Its actions are threat responses shaped by signature logic, application identification and the security policy, not the first-match rule decisions that Section~\ref{sec:model} models. An attribution of a model's error change to individual rule mutations would need the risks of intermediate policies that no such export records, and whether endpoint records could ever replace them is a property of the observation channel. Section~\ref{sec:model} therefore studies the most favorable version of that channel, complete and noise-free endpoint logs with stable rule identities, so that any non-identification found there also holds for coarser endpoint logs of the same change.

\FloatBarrier
\section{Methodology}
\label{sec:model}

\subsection{Study Flow}

\begin{figure*}[t]
  \centering
  \includegraphics[width=\textwidth]{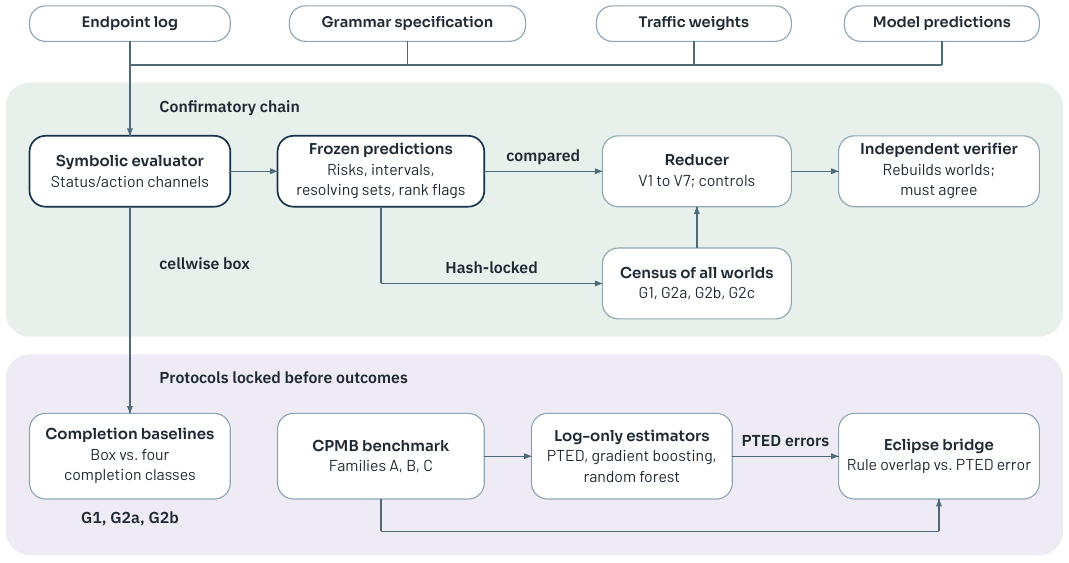}
  \caption{Study flow from the symbolic evaluator and its frozen predictions to the census, the independent verifier and the matched baselines.}
\label{fig:study-flow}
\end{figure*}

The study connects a formal characterization with three empirical tests, as shown in~Fig.~\ref{fig:study-flow}. For every endpoint observation, the characterization gives a condition under which a coalition risk is identified, an interval for every risk, and a sufficient set of measurements that resolves the rest. The condition is also necessary when the grammar realizes every assignment that the evaluator leaves open. These predictions are computed from the endpoint observation and the grammar specification, frozen before any intermediate outcome exists, and compared with an exact enumeration of every grammar world that an independently implemented verifier rebuilds. The matched baselines then ask what the characterization adds over completion methods for incomplete games and whether stronger log-only learners change the controlled benchmark's verdict. In the figure, CPMB denotes the Counterfactual Policy-Mutation Benchmark and PTED denotes the Policy-Transition Error Decomposition.

In the upper panel of~Fig.~\ref{fig:study-flow}, which forms the confirmatory chain, the evaluator reads the endpoint log, the grammar specification, the traffic weights and the model's predictions, and the prediction stage writes its tables and their hashes before the census starts. The census, its reducer and the verifier then compare those tables with the enumerated worlds through prespecified criteria and negative controls. The lower panel holds the matched baselines, which run on the same grammars and on the Counterfactual Policy-Mutation Benchmark under protocols that were locked before their outcomes.

\subsection{Policies, Mutations and Coalition Risks}

A finite ordered set $X$ of header cells carries integer traffic weights $w(x)>0$, and $A$ is a finite action alphabet with a default action $a_d$. A fixed model assigns each cell a predicted action $f(x)\in A$. A policy is a ranked list of rule versions followed by a default rule, and its first-match decision at $x$ is the action of the first version whose match set contains $x$. A change is described by ranked slots $s=1,\ldots,n$, each carrying one mutation $m(s)$ from a player set $N$ with $|N|=n$. A slot has an initial version $v_0(s)$, absent for a birth, and a final version $v_1(s)$, absent for a deletion. For a coalition $S\subseteq N$, the policy $P_S$ lists, in slot order, $v_1(s)$ if $m(s)\in S$ and $v_0(s)$ otherwise, skipping absent versions, so that $P_\emptyset$ is the policy before and $P_N$ the policy after the change. Mutations of different slots commute because each slot contributes at most one version to a coalition policy, and which version it contributes depends only on whether the coalition contains its own mutation.

Each world $W$ assigns every version a match set $M_W(v)\subseteq X$ and an action, and a grammar is a set $\Omega$ of worlds. The action of $P_S$ at cell $x$ in world $W$ is written $a_S(x;W)$, and the coalition risk is the weighted disagreement between the model and the policy,
\begin{equation}
R(S;W)=\sum_{x\in X} w(x)\,\ell\big(f(x),a_S(x;W)\big),
\label{eq:risk}
\end{equation}
with the 0-1 loss $\ell(f(x),a)=\mathbf{1}[a\neq f(x)]$. The signed Shapley value of mutation $i$ is
\begin{equation}
\phi_i=\sum_{T\subseteq N,\; i\notin T}\frac{|T|!\,(n-|T|-1)!}{n!}\,\big[R(T\cup\{i\})-R(T)\big],
\label{eq:shapley}
\end{equation}
which is linear in the risk vector and is written $\phi=\Gamma R$, where $c_i(S)$ denotes the coefficient of $R(S)$ in $\phi_i$. The value averages each mutation's marginal effect over the orders in which the mutations could have been introduced, the estimand of the change-attribution methods of Section~\ref{sec:related}, so it depends on intermediate policies even when the change is deployed at once. When ${\sum_j|\phi_j|>0}$, the share of mutation $i$ is $\sigma_i=|\phi_i|/\sum_j|\phi_j|$; otherwise the share vector is undefined. Absolute normalization measures the magnitude of each contribution and not its direction, so signed values are reported alongside shares.

\subsection{Endpoint Observation and the Symbolic Evaluator}

The observation $O(W)$ contains, for every cell, the action and the stable identity of the winning version of $P_\emptyset$ and of $P_N$. For an observation $o$, the compatible worlds are $\Omega(o)=\{W\in\Omega:O(W)=o\}$, and a functional of the world, such as $R(S)$, $\phi$ or the share vector, is identified at $o$ when it is constant on $\Omega(o)$. The grammar specification, $w$ and $f$ are known, while realized match sets, unrevealed actions and every intermediate policy are hidden. This observation is the most favorable endpoint log a firewall could produce, since it is complete, noise-free and carries rule identities that persist across the change. The change takes effect in one commit, so no intermediate policy is ever in force; separately committed edits leave logs of intermediate policies, which log-based change analysis exploits~\cite{xiang2019pdiff}.

Unlike the observation, the grammar specification is structural knowledge of the change, such as the kinds and ranks of the edits that a change record lists without their match conditions. An analyst without it faces a larger set of compatible worlds, so every non-identification result below holds a fortiori, whereas the identification results need it. Hiding is a per-cell notion, because the status of a version at a cell can stay unknown only where a higher-ranked version wins at the endpoints that contain it; this happens in the shadowing, generalization, correlation and redundancy anomalies of the taxonomy~\cite{alshaer2004modeling}, and the characterization uses shadowing in this per-cell sense.

To summarize what an observation reveals, the symbolic evaluator maintains a knowledge base $K$. For every version $v$ and cell $x$, $K$ holds a status $\mathrm{st}(v,x)$ that is MATCH, NOMATCH or UNKNOWN, and for every version a nonempty action set $\mathrm{act}(v)\subseteq A$. The knowledge base is sound for $o$ when every world in $\Omega(o)$ agrees with it. The rules that build $K$ from $o$ and the constraints of the grammar are listed in Table~\ref{tab:rules}. Rules R1 and R2 encode first match at the two endpoints, and rules R3 to R7 propagate consequences of constraints that hold in every world of the grammar, so each step preserves soundness.

\begin{table}[tb]
\centering
\caption{Inference rules of the symbolic evaluator.}
\label{tab:rules}
\footnotesize
\setlength{\tabcolsep}{3pt}
\begin{tabular*}{\columnwidth}{@{\extracolsep{\fill}}>{\raggedright\arraybackslash}p{0.09\columnwidth}>{\justifying\arraybackslash\setlength{\parindent}{0pt}}p{0.84\columnwidth}@{}}
\toprule
Rule & Statement \\
\midrule
R1 & At each endpoint and positive-weight cell, the winning version is MATCH and every version ranked above it is NOMATCH. \\
R2 & The winning version's action set is intersected with the observed action. \\
R3 & Interval grammars only: match sets are nonempty contiguous intervals, so known matches and nonmatches propagate along the cell order. \\
R4 & An action-only edit (flip or remap) keeps the match set, so known statuses are copied between its two versions. \\
R5 & An expansion contains its initial version: a match of $v_0$ implies a match of $v_1$, and a nonmatch of $v_1$ implies a nonmatch of $v_0$. \\
R6 & An expansion keeps the action; a flip complements a binary action; a remap changes the action. \\
R7 & The default rule matches every cell with its known action. \\
\bottomrule
\end{tabular*}
\end{table}

Rule R1 carries the first-match order into the knowledge base, so a misspecified R1 provides a natural negative control. Under last-match semantics, the sound inference of R1 would mark the versions ranked below the winner instead of those above it, and the negative controls of Section~\ref{sec:design} replace R1 by this misspecified variant to show that the tests can detect such an error. Omitting a sound rule makes the evaluator less complete but never unsound.

For a coalition $S$ and a cell $x$, the evaluator walks the versions of $P_S$ in rank order. A NOMATCH version is skipped, an UNKNOWN version adds its action set to the candidate set $C(S,x)$ and the walk continues, a MATCH version adds its action set and stops the walk, and reaching the end adds $a_d$. The cells at which the walk passes an UNKNOWN version before it stops form the status-hidden set $H(S)$, and the other cells form the decided set $D(S)$. The stopping version of a cell is $\delta(S,x)$, the stopping versions of decided cells that carry more than one candidate action form the hidden-action deciders $V(S)$, and $D_v(S)$ is the set of decided cells that $v\in V(S)$ stops. With $L(S,x)=\{\ell(f(x),a):a\in C(S,x)\}$ and the rule loss profile $g_v^S(a)=\sum_{x\in D_v(S)}w(x)\,\ell(f(x),a)$, a coalition has
\begin{itemize}
\item a \emph{status channel} at $x\in H(S)$ when $|L(S,x)|\ge 2$, and
\item an \emph{action channel} at $v\in V(S)$ when $g_v^S$ is not constant on $\mathrm{act}(v)$.
\end{itemize}
The predicted risk-exposure set $E_R(o)$ contains the coalitions with at least one channel, and the exposure set $E(o)$ contains the coalitions with $|C(S,x)|\ge 2$ at some cell. The rule-coupled interval of a coalition risk is
\begin{multline}
\mathrm{lo}^*(S)=\sum_{x\in H(S)}w(x)\min L(S,x)+\sum_{v\in V(S)}\min_{a\in \mathrm{act}(v)}g_v^S(a)\\
+\sum_{\substack{x\in D(S)\\ |\mathrm{act}(\delta(S,x))|=1}}w(x)\,\ell\big(f(x),\mathrm{act}(\delta(S,x))\big),
\label{eq:interval}
\end{multline}
with $\mathrm{hi}^*(S)$ defined by maxima in place of minima. In the last sum, $\ell$ is evaluated at the unique action in the singleton set $\mathrm{act}(\delta(S,x))$. The cellwise box $\mathrm{lo}(S)=\sum_x w(x)\min L(S,x)$ and $\mathrm{hi}(S)=\sum_x w(x)\max L(S,x)$ ignores the coupling of cells that share a decider.

\subsection{Shadow-Exposure Characterization}

The characterization relates the channels of a coalition to the identification of its risk. It holds under four assumptions: a finite cell set with positive integer weights and the 0-1 loss (A1), first-match decisions with a default rule (A2), commuting single-slot mutations (A3), and the complete endpoint observation defined above (A4). A grammar is K-complete for $S$ at $o$ when every assignment of statuses and actions to the versions of $P_S$ that agrees with $K$ is realized by some world in $\Omega(o)$.

\begin{proposition}[Shadow exposure]
\label{prop:main}
Under A1 to A4, let $K$ be sound for $o$.
\begin{enumerate}
\item[(a)] For every coalition $S$ and every $W\in\Omega(o)$, $\mathrm{lo}^*(S)\le R(S;W)\le \mathrm{hi}^*(S)$ and $\mathrm{lo}(S)\le\mathrm{lo}^*(S)\le\mathrm{hi}^*(S)\le\mathrm{hi}(S)$. If $S$ has neither a status channel nor an action channel, $R(S)$ is identified at $o$ and equals $\mathrm{lo}^*(S)$. Hence the set of coalitions with a non-identified risk lies in $E_R(o)$, which lies in $E(o)$.
\item[(b)] If $\Omega$ is K-complete for $S$ at $o$, then $R(S)$ is identified at $o$ if and only if $S\notin E_R(o)$.
\item[(c)] If every coalition risk is identified at $o$, then $\phi$ is identified, and so is the share vector or its undefined status. If $K$ contains the endpoint facts of R1, R2 and R7, then $\emptyset$ and $N$ lie outside $E_R(o)$, and when the matrix $\Gamma(o)$ with entries $c_i(S)$, $S\in E_R(o)$, has full column rank, $\phi$ is identified at $o$ if and only if every coalition risk is identified at $o$.
\end{enumerate}
\end{proposition}

Part (a) contains the singleton-loss criterion of the evaluator, which identifies a risk when every cell offers a single candidate loss, and extends it to coalitions whose hidden-action deciders have a constant loss profile, where the candidate losses at single cells differ but their sum over the decided cells does not. Part (b) states that, once the grammar is K-complete, exposure implies non-identification except for exactly these two invariances, loss invariance at a status-hidden cell and a constant rule loss profile. The proofs below rest on two properties of the evaluator's walk, which Lemma~\ref{lem:walk} states.

\begin{lemma}[Walk soundness]
\label{lem:walk}
Let $K$ be sound for $o$, let $S$ be a coalition and let $W\in\Omega(o)$.
\begin{enumerate}
\item[(i)] At every cell $x$, the action of $P_S$ in $W$ is a candidate of the walk, $a_S(x;W)\in C(S,x)$, so that $\ell(f(x),a_S(x;W))\in L(S,x)$.
\item[(ii)] At every decided cell $x\in D(S)$, the stopping version $\delta(S,x)$ is the first version of $P_S$ that matches $x$ in $W$, so that $a_S(x;W)$ is the action of $\delta(S,x)$ in $W$ and lies in $\mathrm{act}(\delta(S,x))$.
\end{enumerate}
Both statements also hold for every assignment of statuses and actions to the versions of $P_S$ that agrees with $K$.
\end{lemma}

\begin{IEEEproof}
The walk never skips the version that decides a cell in $W$ and never stops before reaching it, which yields both parts. For part (i), let $u$ be the first version of $P_S$ that matches $x$ in $W$, or the default rule if no version does. Every version ranked before $u$ misses $x$ in $W$, so by soundness its status is NOMATCH or UNKNOWN, and the walk does not stop there. The version $u$ matches $x$, so its status is MATCH or UNKNOWN, and the walk adds $\mathrm{act}(u)$, which contains the action of $u$ in $W$.

At a decided cell $x\in D(S)$, which part (ii) concerns, no version ranked before $\delta(S,x)$ is UNKNOWN, because $x$ is decided, and none is MATCH, because the walk would have stopped there. All of them are therefore NOMATCH and, by soundness, miss $x$ in $W$. The version $\delta(S,x)$ is MATCH or the default, so it matches $x$ in $W$ and is the first matching version. The argument uses only the agreement of the statuses and actions with $K$, so it applies to every assignment that agrees with $K$.
\end{IEEEproof}

\begin{IEEEproof}[Proof of Proposition~\ref{prop:main}(a)]
Fix $W\in\Omega(o)$ and write $\ell_x=\ell(f(x),a_S(x;W))$ for the loss at a cell $x$. The risk of Eq.~\eqref{eq:risk} splits into three sums, over the status-hidden cells, over the decided cells whose stopping version has a single action, and over the cells that the hidden-action deciders stop:
\begin{multline*}
R(S;W)=\sum_{x\in H(S)}w(x)\,\ell_x+\sum_{\substack{x\in D(S)\\ |\mathrm{act}(\delta(S,x))|=1}}w(x)\,\ell_x\\
+\sum_{v\in V(S)}\ \sum_{x\in D_v(S)}w(x)\,\ell_x.
\end{multline*}
By Lemma~\ref{lem:walk}(i), each term of the first sum lies between $w(x)\min L(S,x)$ and $w(x)\max L(S,x)$. By Lemma~\ref{lem:walk}(ii), each term of the second sum equals the corresponding term of Eq.~\eqref{eq:interval}. Also by Lemma~\ref{lem:walk}(ii), all cells of $D_v(S)$ take the action $a$ of $v$ in $W$, so the inner sum of the third term equals $g_v^S(a)$ for some $a\in\mathrm{act}(v)$ and lies between the minimum and the maximum of $g_v^S$. Summing the three bounds gives $\mathrm{lo}^*(S)\le R(S;W)\le\mathrm{hi}^*(S)$.

The interval lies inside the cellwise box because the first two sums are common to both, and at a cell stopped by $v\in V(S)$ the candidate set is $\mathrm{act}(v)$. A sum of cellwise minima cannot exceed the minimum of the sum,
\[
\sum_{x\in D_v(S)}w(x)\min_{a\in\mathrm{act}(v)}\ell\big(f(x),a\big)\le\min_{a\in\mathrm{act}(v)}g_v^S(a),
\]
and the reverse inequality holds for maxima, so $\mathrm{lo}(S)\le\mathrm{lo}^*(S)\le\mathrm{hi}^*(S)\le\mathrm{hi}(S)$.

Without a status channel, every $L(S,x)$ with $x\in H(S)$ is a singleton, and without an action channel, every $g_v^S$ is constant. The bounds then coincide, and $R(S;W)=\mathrm{lo}^*(S)$ for every $W\in\Omega(o)$. A status channel requires $|C(S,x)|\ge 2$, and an action channel requires a decided cell whose candidate set is $\mathrm{act}(v)$ with at least two actions, so either channel places $S$ in $E(o)$.
\end{IEEEproof}

\begin{IEEEproof}[Proof of Proposition~\ref{prop:main}(b)]
Identification outside $E_R(o)$ follows from part (a), so only the converse needs a proof. Let $S\in E_R(o)$. The risk depends on a world only through the statuses and actions of the versions of $P_S$, so it suffices to exhibit two assignments that agree with $K$ and give different risks; K-completeness then realizes both in $\Omega(o)$.

A status channel at a cell $x$ yields two assignments that differ only in the entry that decides $x$. The entries of the walk at $x$ contain actions $a$ and $a'$ with different losses. When they come from different entries $e$ and $e'$, keep them. When both come from one entry, a second entry exists because the walk at a status-hidden cell passes an UNKNOWN entry before it stops. Any action of this second entry has a loss that differs from that of $a$ or of $a'$, giving a pair from different entries. Fix one action per version inside its action set, with $e$ and $e'$ carrying the chosen actions, and identical statuses at every other cell. At $x$, the first assignment sets the UNKNOWN entries ranked before $e$ to NOMATCH and $e$ to MATCH, and the second does the same for $e'$. Every entry can decide $x$ in this way because every entry before the stopping version is UNKNOWN. The two risks differ by $w(x)\,|\ell(f(x),a)-\ell(f(x),a')|>0$.

An action channel at a version $v$ yields two assignments that differ only in the action of $v$. Choose $a,a'\in\mathrm{act}(v)$ with $g_v^S(a)\neq g_v^S(a')$, identical choices for every other version, and statuses under which $v$ decides no status-hidden cell, which is possible because an UNKNOWN entry precedes the stopping version at every such cell. By Lemma~\ref{lem:walk}(ii), $v$ then decides exactly the cells of $D_v(S)$, and the two risks differ by $g_v^S(a')-g_v^S(a)\neq 0$.
\end{IEEEproof}

\begin{IEEEproof}[Proof of Proposition~\ref{prop:main}(c)]
The vector $\phi$ is a function of the risks, and the share vector or its undefined status is a function of $\phi$, which gives the first statement. The risks $R(\emptyset)$ and $R(N)$ are functions of the endpoint actions, which are observed. When $K$ contains the endpoint facts, every cell of $P_\emptyset$ and of $P_N$ is decided by a single-action version, so $\emptyset$ and $N$ have no channel.

For the rank statement, consider two compatible worlds $W,W'\in\Omega(o)$. Their risk difference vanishes outside the coalitions with a non-identified risk, which lie in $E_R(o)$ by part (a), so
\[
\phi(W)-\phi(W')=\Gamma(o)\,\big[R(W)-R(W')\big]_{E_R(o)},
\]
where $[\cdot]_{E_R(o)}$ restricts a risk vector to the coalitions in $E_R(o)$. With full column rank, $\phi(W)=\phi(W')$ forces $R(W)=R(W')$. By efficiency, $\sum_i\phi_i=R(N)-R(\emptyset)$, so for every proper nonempty coalition the coefficients $c_i(S)$ sum to zero. The columns of $\Gamma(o)$ therefore lie in a subspace of dimension $n-1$, and full column rank requires $|E_R(o)|\le n-1$.
\end{IEEEproof}

\begin{lemma}[A K-complete class]
\label{lem:complete}
Call a grammar unconstrained-region when a version's match set may be any subset of $X$, an expansion requires only $M(v_0)\subseteq M(v_1)$ with a common action, a flip or a remap keeps the match set and changes the action, a birth or a deletion carries one version, and no other constraint links versions or cells. With $K$ the fixed point of R1, R2 and R4 to R7, every unconstrained-region grammar is K-complete for every coalition at every observation.
\end{lemma}

\begin{IEEEproof}
The fixed point of R1, R2 and R4 to R7 is sound, because R1 and R2 follow from first match, R4 to R6 from the class constraints and R7 from the default. The interval rule R3 encodes contiguity, which the class does not impose, and is excluded. The fixed point is reached after finitely many steps, because every rule only replaces an UNKNOWN status or removes actions from a finite action set.

Completeness follows from a world built slot by slot for an assignment to the versions of $P_S$ that agrees with $K$.
\begin{itemize}
\item A used version takes the match set and the action of the assignment.
\item The partner of a flip or a remap takes the same match set, which agrees with $K$ because R4 equalizes their known statuses. Its action differs from the used version's action and lies in its own action set. Such an action exists because, at the fixed point of R6, every action left in the used version's action set has a complement, for a flip, or a different action, for a remap, in the partner's action set.
\item The partner of an expansion takes the used version's action, which R6 makes common. An unused final version takes the used initial version's match set together with every cell where $K$ marks the final version MATCH. An unused initial version takes the cells where $K$ marks it MATCH, which lie in the used final version's match set by R5. In both cases, R5 keeps the result consistent with $K$.
\item A version that $P_S$ never uses takes the cells where $K$ marks it MATCH and any action in its action set.
\end{itemize}
Every version of the resulting world agrees with $K$ and satisfies the class constraints, and the endpoint facts of R1, R2 and R7 reproduce the observed winners and actions at every cell. The world therefore lies in $\Omega(o)$ and realizes the assignment.
\end{IEEEproof}

\begin{corollary}[Binary interval grammars]
\label{cor:binary}
In a grammar with two actions whose match sets are intervals, whose remapped rule is a binary flip, and whose birth and expansion slots are ranked first and second, as in G1 and G2a, every status-hidden exposed cell is a status channel and no coalition has a hidden-action decider, so $E_R(o)=E(o)$ and $[\mathrm{lo}^*(S),\mathrm{hi}^*(S)]=[\mathrm{lo}(S),\mathrm{hi}(S)]$ for every coalition.
\end{corollary}

\begin{IEEEproof}
With two actions, every status-hidden exposed cell is a status channel, because $|C(S,x)|\ge 2$ means $C(S,x)=A$, which contains $f(x)$, so the cell carries two distinct losses.

No coalition has a hidden-action decider, and the ranks of the birth and expansion slots guarantee it. The birth version wins at every cell of its nonempty interval in $P_N$, and the initial expansion version wins at every cell of its interval in $P_\emptyset$, so R1, R2 and R6 fix their actions. A version whose action set keeps two actions is therefore the flipped or the deleted version, which never wins at either endpoint. A known MATCH of such a version can arise only at a single cell enclosed by the expansion, where the expansion slot, ranked above it, stops the walk of every coalition first. Hence no hidden-action version stops a decided cell, $V(S)$ is empty, the sum over $V(S)$ in Eq.~\eqref{eq:interval} vanishes, and the interval equals the box.
\end{IEEEproof}

The limits of these statements determine what the tests below can show. The converse of part (a) is not claimed outside K-complete grammars, and the interval grammars used below are not K-complete, so the gap between exposure and non-identification there is measured and reported rather than predicted. That Shapley identification rests on the identification of every coalition value~\cite{jung2022doInterventions}, and that Shapley values can fail to be point-identified~\cite{lee2026improvingCausal}, are not new. Part (c) implies that unidentified risks can leave $\phi$ identified only where the rank condition fails, and no converse from shares to $\phi$ is claimed. By Corollary~\ref{cor:binary}, parts (a) and (b) predict nothing beyond the singleton-loss criterion in the binary interval grammars G1 and G2a, and the three-action interval grammar G2b exercises the action channel without strict tightening of the interval. Strict tightening, cross-cell balancing of equal prediction masses and the exactness of part (b) are exercised only by the unconstrained-region grammar G2c, which was added to the design so that part (b) could fail.

\FloatBarrier
\section{Experimental Design}
\label{sec:design}

\subsection{Grammars and Strata}

Four finite grammars instantiate the model, and Table~\ref{tab:grammars} lists their slots, worlds and strata. A stratum fixes a traffic-weight vector and a prediction vector. The weights are uniform, left-heavy (4, 3, 2, 1; in G2a 5, 4, 3, 2, 1), right-heavy (the reverse) or center-heavy (1, 3, 3, 1; in G2a 1, 2, 3, 2, 1). The predictions are either the initial policy's actions or one constant vector per action, with the additional fixed vector (Allow, Deny, Allow, Deny) in G2c. G1 is the grammar of an earlier exploratory census whose outcomes were already known, so its run checks the implementation and the corollaries rather than testing the characterization. G2a adds a deletion and a fifth cell, G2b adds a third action and a free remap whose target can stay hidden, and G2c drops the interval constraint so that Lemma~\ref{lem:complete} applies and part (b) of Proposition~\ref{prop:main} becomes a falsifiable prediction.

\begin{table*}[t]
\centering
\caption{Grammars, worlds and strata of the census.}
\label{tab:grammars}
\footnotesize
\begin{tabular*}{\textwidth}{@{\extracolsep{\fill}}>{\raggedright\arraybackslash}p{1.10cm}>{\raggedright\arraybackslash}p{2.55cm}>{\raggedright\arraybackslash}p{4.75cm}r>{\raggedright\arraybackslash}p{3.05cm}>{\raggedright\arraybackslash}p{3.45cm}@{}}
\toprule
Grammar & Actions and cells & Slots in rank order (players) & Worlds & Strata & Evaluator and role \\
\midrule
G1 & Drop, Allow; 4 & birth $B$; interval expansion $E$; binary flip $M$ (3) & 20,000 & 4 weights $\times$ 3 predictions & R1 to R7; known-input check \\
G2a & Drop, Allow; 5 & birth $B$; interval expansion $E$; deletion $D$; binary flip $M$ (4) & 2,970,000 & 4 weights $\times$ 3 predictions & R1 to R7; prospective test \\
G2b & Drop, Allow, Deny; 4 & birth $B$; interval expansion $E$; free remap $M$ (3) & 135,000 & 4 weights $\times$ 4 predictions & R1 to R7; prospective test \\
G2c & Drop, Allow, Deny; 4 & birth $B$ on any subset; subset expansion $E$; free remap $M$ on any subset (3) & 1,119,744 & 4 weights $\times$ 5 predictions & R1, R2, R4 to R7; prospective exactness test \\
\bottomrule
\end{tabular*}
\par\smallskip
\noindent\begin{minipage}{\textwidth}
\noindent\footnotesize\itshape\justifying Notes. Every grammar uses Drop as the default action. Interval grammars use nonempty intervals and strict expansions that keep the action, while G2c allows any subset, the empty set included, and expansions that may keep the region.
\end{minipage}
\end{table*}

The grammars in Table~\ref{tab:grammars} are deliberately small, because every world is enumerated and every coalition risk is computed exactly; each stratum evaluates every world, so the census covers 240,000, 35,640,000, 2,160,000 and 22,394,880 stratum-world evaluations. Their size bounds what the census can show. Within these grammars the census can refute the characterization and confirm its predictions, but it cannot establish how often non-identification occurs in deployed rule bases.

\subsection{Frozen Predictions, Criteria and Controls}

A prediction stage enumerated each grammar's worlds but evaluated only the two endpoint policies and ran the evaluator on every distinct observation. For each stratum, observation and coalition, it wrote the channel decomposition, membership in $E_R(o)$, the identified value $\mathrm{lo}^*(S)$ outside $E_R(o)$, the interval $[\mathrm{lo}^*(S),\mathrm{hi}^*(S)]$, the cellwise box and the rank flag of $\Gamma(o)$. A static check confirmed that this stage never built an intermediate policy. The prediction tables and their digests were bound by a protocol lock before the census started, and the reducer had to regenerate every stratum's digest exactly before any criterion of that stratum was evaluated.

The census then enumerated every world in atomic chunks, recorded each world's observation key and the action vector of every coalition, and merged the chunks into a lossless table from which every identification question can be answered. The worlds of a stratum that share an observation form an observation group, and a coalition is action-non-identified in a group when its action at some cell differs between two worlds of the group. The frozen exposure set of a grammar collects the coalitions that the frozen predictions place in $E(o)$ for some observation. Seven primary criteria and one exactness criterion count violations of the frozen predictions, and each must be zero:
\begin{itemize}
\item V1, a coalition action outside the evaluator's candidate set;
\item V2, an action-non-identified coalition outside the frozen exposure set;
\item V3, a non-identified risk of a coalition outside $E_R(o)$;
\item V4, a world in which a coalition outside $E_R(o)$ has a risk other than $\mathrm{lo}^*(S)$;
\item V5 and V5b, a risk outside $[\mathrm{lo}^*(S),\mathrm{hi}^*(S)]$ or an interval outside the cellwise box;
\item VR, an observation with full-rank $\Gamma(o)$ at which some risk differs while $\phi$ is constant;
\item V7, the exactness criterion, in G2c only, an identified risk of a coalition inside $E_R(o)$.
\end{itemize}
Criteria V3 to VR test parts (a) and (c) of Proposition~\ref{prop:main}, and V7 tests part (b). A positive count with an exact witness would fire the locked kill criterion K3 and would be classified as a code, prediction, scope or theorem error. A secondary tightness prediction requires every coalition in the frozen exposure set to be action-non-identified in at least one observation group. Because the statements are proved, the census mainly tests their implementation and their scope; unless a proof is wrong, it can fail only through a coding error, an unsound rule or a grammar outside the assumptions, and the negative controls below show that it detects such failures.

Negative controls were specified so that the criteria they target could be shown to fail when their premise is broken:
\begin{itemize}
\item STATUS\_BLIND removes the status channel and ACTION\_BLIND the action channel from $E_R(o)$, and both must produce V3 violations;
\item DEFAULT\_DECIDER replaces the decider's action by the default in $\mathrm{lo}^*(S)$ and must produce V4 violations;
\item EXPOSURE\_AS\_RISK replaces $E_R(o)$ by $E(o)$ in G2c and must produce V7 violations;
\item WITH\_R3 adds the interval rule to the evaluator of G2c, where it is unsound, and must produce soundness violations or contradictions;
\item two misspecified evaluators, one with last-match inference and one without the birth slot, must produce V1 violations.
\end{itemize}
V2, V5, V5b and VR have no dedicated negative control.

Positive controls require that all coalition risks identify every share and that measuring every coalition of the frozen exposure set resolves every group. An independently written verifier that imports no runner code rebuilt every world with its own enumerator and per-cell interpreter. It recomputed the evaluator, the channels, the intervals, the rank flags, every criterion and the STATUS\_BLIND, ACTION\_BLIND, DEFAULT\_DECIDER and EXPOSURE\_AS\_RISK controls, and it had to agree with the runner exactly. For the interval rule added to G2c, the verifier checked only that the control fires, and the runner alone counted the two misspecified evaluators.

\subsection{Matched Completion Baselines}

The completion comparison asks whether exact grammar realizability narrows the attribution bounds beyond what generic completion classes give. The analysis unit is the comparator problem, which pools the observation groups of a stratum that share the same unknown coalitions, known risks and cellwise box, and therefore the same completion set under every comparator. A group enters only if its unknown coalition risks are not empty and all its members have defined shares. For each problem, the realizable share diameter $d_{\mathrm{real}}$ is the largest total-variation (TV) distance, half the $\ell_1$ distance, between the shares of compatible worlds within any of its groups, which is conservative for the realizability claim. Each comparator $c$ gives a diameter $d_c$ over its own completion set, computed exactly by vertex enumeration in G1 and by certified linear-fractional programs over the sign orthants of the Shapley values in G2a and G2b.

Six set comparators, all fixed before the outcomes, supply the completion sets against which realizability is measured. C0\_sym, the primary comparator, is the symbolic cellwise box of the evaluator. C0\_triv lets every unknown risk range over $[0,\sum_x w(x)]$ and is reported only for scale. C1\_sa, C2\_cvx, C3\_pos and C4\_mono intersect C0\_sym with the superadditive, supermodular, positive-dividend and monotone classes of the centered risk game $v(S)=R(S)-R(\emptyset)$, whose values are changes in error. These classes are usually stated for games whose values are gains, and the protocol applied them in this orientation only. A comparator is applicable to a problem when its set contains a game with defined shares and every realizable risk vector of the problem lies in its class. Point completions~\cite{cerny2025newValue} were also computed, as a secondary comparison that enters no verdict and is reported only in the completion outputs described under Data availability; G2c, added only to test part (b), was not part of the comparison.

For each comparator, $\Delta_c=d_c-d_{\mathrm{real}}$ is the narrowing that realizability adds, and $p_c$ is the share of applicable problems with $\Delta_c\ge 0.05$, the materiality threshold fixed before any outcome. The realizability-gain claim against $c$ is supported when at least 30 problems are applicable and $p_c\ge 1/2$; otherwise the locked kill criterion K2 fires for that comparator, the claim is dropped, and the counts and effect sizes are reported regardless. A completion class is infeasible for a problem when no game of the class lies in the box and agrees with the known risks. Class feasibility was decided by exact linear programs with rational certificates, and feasibility without the box by exact certificates, which for the positive-dividend class follow~\cite{cerny2024positivity} and otherwise are Farkas multipliers, feasible points or violated known inequalities, so that every infeasibility is verifiable. G1 was analyzed as a complete enumeration of 12,719 problems, and G2a and G2b through frozen hash samples of 1,200 and 1,920 problems with equal quotas per stratum, to which all G2 point statements are restricted.

\subsection{Controlled Benchmark and Stronger Learners}

The Counterfactual Policy-Mutation Benchmark (CPMB) tests log-only attribution with an exact oracle in a separate Allow, Drop and Deny space. Three independently implemented ordered-rule generator families with 24 base policies each produce mixed scenarios that combine context birth, match-region expansion and stable-context action remapping, together with stable-policy, administrative-rename and covariate-shift-only controls. Family A uses categorical tag and zone rules, Family B numeric prefix and port-range rules, and Family C, specified after the Family B outcome and frozen before its own evaluation, beta-distributed rule variables, correlated remapping support and heavy-tailed volume. Each policy has two evaluation-traffic seeds with 12,000 events each, and a fixed 300-tree XGBoost action probe~\cite{ref55} fitted on the reference state supplies the model whose error change is attributed. The oracle evaluates all eight mutation coalitions on the same traffic and returns the Shapley values of Eq.~\eqref{eq:shapley} and their shares; the loss of an estimate is its total-variation distance to the oracle shares. The generators were calibrated only on prespecified aggregates of a separate traffic-log export of the same enterprise; no rule names, identifiers, feature values, timestamps or events were imported.

\tighterparagraph Under test, the Policy-Transition Error Decomposition (PTED) aligns pseudonymous context and action summaries of the two states and maps 20 aggregate log signatures to nonnegative shares through a ridge estimator selected by leave-one-policy-out development on Family A and frozen before the single Family B evaluation and the prospective Family C evaluation. A policy's TV is the mean over its scenarios and traffic seeds under rerandomized context aliases, and every gate statistic except the control rate, which counts the 72 policy and control-type units, is computed over the 24 policies of a family.

Success required every locked condition:
\begin{itemize}
\item a policy-median TV at most 0.15, with the upper end of a 2,000-draw policy-bootstrap 95\% interval at most 0.20;
\item a median paired improvement of at least 0.10 over the strongest frozen allocator, the Family A mean share, together with a one-sided $p<0.05$ for the mean paired improvement in 100,000 policy-level sign flips;
\item alias degradation, the policy-median TV under rerandomized minus stable aliases, at most 0.05;
\item degradation relative to the estimator's own Family A leave-one-policy-out median TV at most 0.07;
\item control false positives at most 5\% with a Wilson upper bound below 10\%, where a policy and control type counts as positive when its attributed error exceeds 5\% of the reference error in either seed;
\item and a mean covariate-shift attribution ratio at most 0.10.
\end{itemize}

The matched learner baseline replaced the ridge estimator by gradient-boosted trees and random forests on the same 20 signatures, tuned within a locked and bounded grid by the same Family A development, frozen after a development gate, and evaluated once on Families B and C under the same gates. The locked kill criterion K4 fires if either learner passes every gate in both families, which would withdraw the information-limit reading of the PTED failure, namely that the aggregate signatures carry too little information for the locked fidelity; a failure of the learners cannot establish that reading. The signatures, the alignment, the ridge selection, the learner grids and the selected configurations are specified in the Supplementary Material.

One deviation of the frozen benchmark from its locked protocol, identified after the evaluations, is disclosed because it bears on the bridge analysis below. The protocol treated partial eclipse, in which a birth overwrites part of another mutation's region, as a separate Family A robustness condition, assigned full eclipse to a residual and named a policy-difference oracle as an upper reference. The frozen generators instead allow partial eclipse in every mixed scenario and have no residual channel, so the oracle shares include eclipsed contributions, and neither the robustness condition nor the policy-difference reference was implemented. The verdicts reported below are those of the frozen implementation, verdicts under the protocol's residual oracle were not computed, and the deviation motivates the measurement of eclipsed rows in the bridge analysis.

\subsection{Eclipse Bridge Analysis}

The bridge analysis asks whether the benchmark failure is associated with rule overlap. In every mixed scenario a birth can overwrite part of an expansion or a remapping region, and the share of evaluation rows decided by such eclipsed regions was measured from the generator's deterministic seeds. The primary statistic is the mean, over Families B and C, of the within-family Spearman correlation between a policy's eclipsed-row share and PTED's policy TV, tested one-sided for a positive association with 100,000 within-family permutations and given a 2,000-draw policy-cluster bootstrap interval. The locked kill criterion K5 fires when the permutation $p$ is at least 0.05, and its locked reading is only that no bridge is shown. PTED was also rescored against an oracle that excludes the eclipsed rows. Because PTED's outcomes were already known, every output carries the label of a prespecified secondary analysis, and no result can change the Family B and C verdicts.

\subsection{Computation, Locking and Delivery}

All census, reducer, verifier and completion stages ran on a shared Linux virtual private server with one worker at reduced priority, memory limits and per-unit and whole-run time limits. They used the Python standard library with exact integer and rational arithmetic, except that the G2a and G2b completion stage solved its linear programs with the HiGHS solver of SciPy and certified every result in exact rational arithmetic. The benchmark stages ran on a separate shared Linux host in an isolated environment pinned to the versions of the frozen benchmark code (Python 3.12, NumPy 2.3.5, SciPy 1.18.1, pandas 2.3.3, scikit-learn 1.9.0 and XGBoost 3.4.0), after positive controls had reproduced the outputs of the frozen benchmark scripts.

Every protocol was hash-locked in the project's records before its first run (an internal lock, not an external registration). Every stage ran under a hash-approved execution contract with atomic units, heartbeats and resumable checkpoints, and every delivered run was transferred as an archive with a receipt and verified locally before any result was read. The code, configurations, aggregate outputs and verification reports are described under Data availability. OpenAI ChatGPT Codex and Anthropic Claude Code assisted with developing and debugging this code and with the analysis.

\FloatBarrier
\section{Results}
\label{sec:results}

\subsection{Characterization Checks on the Known Grammar}

The known-input run on G1 reproduced the earlier census and confirmed the corollaries in every stratum. All 20,000 worlds were regenerated with identical coalition action and winner vectors, the criteria V1 to V5b, VR and the corollary checks were zero in all 12 strata, and the exposed and the action-non-identified coalitions coincided, over all observations, as $\{E\}$ and $\{E,M\}$. Every G1 observation had a full-rank $\Gamma(o)$, so part (c) of Proposition~\ref{prop:main} applied throughout, and the independent verifier agreed with every count. In this interval grammar the converse of part (a) failed in 14,784 group and coalition pairs, all of them of the pinning kind, in which the grammar's interval constraint fixes a loss that the evaluator leaves open; these pairs are measured and not predicted, because G1 is not K-complete.

\begin{figure}[tb]
\centering
\includegraphics[width=\columnwidth]{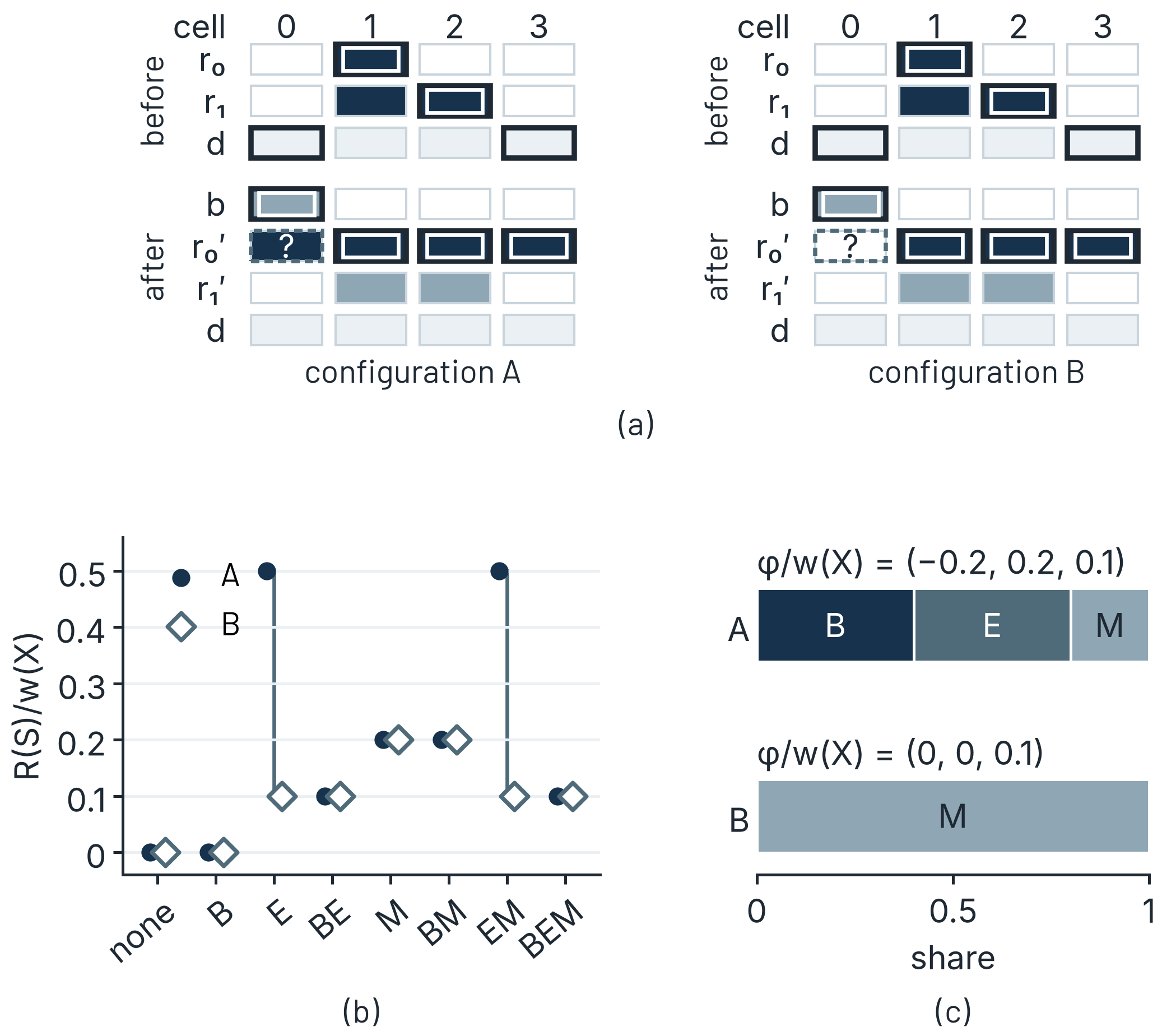}
\caption{Two G1 configurations with identical endpoint observations.}
\label{fig:witness}
\end{figure}

One realizable pair of G1 configurations has identical endpoint observations and different oracle shares, and~Fig.~\ref{fig:witness} uses it to show how the characterization reads on a concrete change. Both configurations start with $r_0=[1,1]$ Allow, $r_1=[1,2]$ Allow and default Drop over the cells $0,\ldots,3$, with weights $w=(4,3,2,1)$ and predictions $f=(\mathrm{Drop},\mathrm{Allow},\mathrm{Allow},\mathrm{Drop})$, then insert a highest-priority Drop rule $b$ on $[0,0]$ and flip $r_1$ to Drop; only the expansion differs, extending $r_0$ to $[0,3]$ in A and to $[1,3]$ in B. In~Fig.~\ref{fig:witness}(a), the rows list the versions before and after the change, dark and light cells mark Allow and Drop matches, outlined cells mark the version that decides each cell, and the dashed cell marks the match status that the endpoint log hides. The coalition risks in~Fig.~\ref{fig:witness}(b) and the signed Shapley values printed in~Fig.~\ref{fig:witness}(c) are divided by the total weight $w(X)=\sum_{x\in X}w(x)=10$ and written $R(S)/w(X)$ and $\phi/w(X)$, and the bars in~Fig.~\ref{fig:witness}(c) show the shares.

The two configurations differ only through a status channel of Proposition~\ref{prop:main} at cell 0, where the birth rule decides after the change in both. In the walk of $\{E\}$ and of $\{E,M\}$, the expanded version of $r_0$ is UNKNOWN at that cell, because the birth rule wins there after the change and the initial version of $r_0$ misses it, so the candidate actions are Allow and Drop while the model predicts Drop. The other six coalition risks, divided by the total weight, coincide in A and B, whereas $R(\{E\})/w(X)$ and $R(\{E,M\})/w(X)$ equal $1/2$ in A and $1/10$ in B, as~Fig.~\ref{fig:witness}(b) shows. These two open risks move the signed Shapley values of $(B,E,M)$, on the same normalized scale, from $(-0.2,0.2,0.1)$ to $(0,0,0.1)$ and the shares from $(0.4,0.4,0.2)$ to $(0,0,1)$ in~Fig.~\ref{fig:witness}(c), so any single estimate incurs a total-variation error of at least 0.4 on one member of the pair.

In B the shares credit the flip with the whole net change, although its final version decides no cell, because the flip raises the error in every coalition without the expansion; Shapley attributions average contributions over intermediate policies and do not name the rules that decide the final policy. More samples from the unchanged endpoints cannot separate the two configurations, because every cell is already observed. The earlier census had also shown that no single intermediate risk resolved every share under the initial-policy predictions, whereas the risks of the two exposed coalitions, $R(\{E\})$ and $R(\{E,M\})$, resolved every share in all twelve strata and formed the only such pair among the fifteen candidates.

\subsection{Prospective Census}

\begin{table*}[t]
\centering
\caption{Prospective census of the frozen predictions in the three larger grammars.}
\label{tab:census}
\footnotesize
\begin{tabular*}{\textwidth}{@{\extracolsep{\fill}}>{\raggedright\arraybackslash}p{7.6cm}rrr@{}}
\toprule
Quantity & G2a & G2b & G2c \\
\midrule
Stratum-world evaluations & 35,640,000 & 2,160,000 & 22,394,880 \\
Stratum observations & 3,763,680 & 470,592 & 2,419,700 \\
Coalitions in the frozen exposure set (all measured non-identified) & 8 of 16 & 4 of 8 & 4 of 8 \\
Primary criteria V1, V2, V3, V4, V5, V5b and VR & 0 & 0 & 0 \\
Exactness criterion V7 & n/a & n/a & 0 \\
Observations with an action channel & 0 & 109,728 & 481,950 \\
Observations with $E_R(o)\neq E(o)$ & 0 & 167,856 & 823,104 \\
Observations with $\mathrm{lo}^*(S)>\mathrm{lo}(S)$ for some $S$ & 0 & 0 & 18,960 \\
Observations with a rank-deficient $\Gamma(o)$ & 1,031,352 & 31,992 & 251,214 \\
\midrule
STATUS\_BLIND control, V3 violations & 6,501,168 & 188,808 & 2,016,912 \\
ACTION\_BLIND control, V3 violations & n/a & 174,744 & 766,362 \\
DEFAULT\_DECIDER control, V4 violations & 314,068,548 & 8,980,612 & 91,955,616 \\
EXPOSURE\_AS\_RISK control, V7 violations & n/a & n/a & 1,338,186 \\
Last-match evaluator, V1 violations & 15,278,602 & 463,208 & 2,999,808 \\
Evaluator without the birth slot, V1 violations & 21,896,864 & 618,576 & 4,835,088 \\
Interval rule added to G2c, V1 violations and contradictions & n/a & n/a & 344,616; 364,364 \\
Independent verifier & agree & agree & agree \\
\bottomrule
\end{tabular*}
\par\smallskip
\noindent\begin{minipage}{\textwidth}
\noindent\footnotesize\itshape\justifying Notes. The frozen exposure set collects the coalitions with an open decision in some observation, and n/a marks a criterion or control that the grammar cannot exercise.
\end{minipage}
\end{table*}

The prospective census confirmed every frozen prediction in the three larger grammars. For each grammar, Table~\ref{tab:census} reports the scale of the census, the primary criteria, the diagnostics that show which parts of Proposition~\ref{prop:main} the grammar exercised, and the negative controls. V3, V4, V5, V5b, VR, V7 and the STATUS\_BLIND, ACTION\_BLIND, DEFAULT\_DECIDER and EXPOSURE\_AS\_RISK controls are summed over the strata of each grammar, while V1, V2 and the last three control rows are computed once per grammar over the census. V1 and the last three control rows count world, coalition and cell triples, and the interval-rule row adds the evaluator's contradictions. V2 counts coalitions, V4, V5 and the DEFAULT\_DECIDER control count world and coalition pairs, VR counts observations, and V3, V5b, V7 and the remaining controls count observation and coalition pairs.

Across the three grammars of Table~\ref{tab:census}, the primary criteria were zero, so no world contradicted the frozen identified values, intervals or rank statements, and the exactness criterion V7 was zero in G2c, where the exposure-as-risk control produced more than a million violations. Every negative control produced the violations it targets, so V1, V3, V4 and V7 were shown able to fail, and the interval rule added to G2c produced both soundness violations and contradictions, which confirms that the rule is unsound outside interval grammars. The tightness prediction held as well, because every coalition of each frozen exposure set was measured as action-non-identified in some observation group, and the positive controls showed that adding the risks of all exposed coalitions resolved every share in every stratum. The independent verifier agreed with zero aggregate and zero record differences on the criteria and on the STATUS\_BLIND, ACTION\_BLIND, DEFAULT\_DECIDER and EXPOSURE\_AS\_RISK controls; the two misspecified-evaluator rows are runner counts, and for the interval rule the verifier confirmed only that the control fires.

Diagnostic counts separate the grammars by the parts of the characterization that each could exercise. In G2a no observation had an action channel and $E_R(o)$ equaled $E(o)$, as Corollary~\ref{cor:binary} requires, so G2a tested the singleton-loss criterion and the rank statement at 3,763,680 observations. G2b exercised the action channel at 109,728 observations and the refinement of $E(o)$ at 167,856, without strict tightening of the interval. Only G2c showed strict tightening, at 18,960 observations, and only G2c tested part (b), whose exactness held in every stratum. The rank condition failed in 27.4\%, 6.8\% and 10.4\% of the observations of G2a, G2b and G2c, where an identified Shapley vector does not certify identified risks. In the two interval grammars, the converse of part (a) failed descriptively in 1,028,160 and 100,944 group and coalition pairs of the pinning kind, which the characterization does not predict outside K-complete grammars.

\subsection{Matched Completion Baselines}

The completion comparison did not support a realizability gain over the cellwise box, and Table~\ref{tab:completion} reports why. Against the primary comparator C0\_sym, exact realizability narrowed the share diameter by at least 0.05 in 45.7\% of the G1 problems, 28.2\% of the G2a problems and 41.5\% of the G2b problems, all below the locked one-half. The 95\% Wilson upper bounds are 0.308 and 0.437 if the equal-quota hash samples of G2a and G2b are treated as simple random samples. K2 therefore fired, and the realizability-gain claim against the symbolic box is dropped in every grammar.

Summaries over observation groups, which the protocol also called for, were not part of the delivered outputs. Computed afterwards from the delivered problem records, the share of observation groups with a material narrowing is 50.7\% in G1, 37.3\% in G2a and 46.5\% in G2b, so the G1 verdict lies close to the threshold and depends on the unit. The locked problem unit, which is conservative for the realizability claim, decides K2. The median narrowing was 1/40 in G1 and zero in G2a and G2b, and no applicable problem had a negative difference, so realizability never widened the bounds.

\begin{table*}[!b]
\centering
\caption{Applicability, material narrowing and class infeasibility of the set completions.}
\label{tab:completion}
\footnotesize
\setlength{\tabcolsep}{3pt}
\begin{tabular*}{\textwidth}{@{\extracolsep{\fill}}lrrrrrrrrr@{}}
\toprule
 & \multicolumn{3}{c}{G1 (12,719 problems)} & \multicolumn{3}{c}{G2a (1,200 problems)} & \multicolumn{3}{c}{G2b (1,920 problems)} \\
Comparator & Applicable & $p_c$ & Infeasible & Applicable & $p_c$ & Infeasible & Applicable & $p_c$ & Infeasible \\
\midrule
C0\_sym (primary) & 12,719 & 0.457 & n/a & 1,200 & 0.282 & n/a & 1,920 & 0.415 & n/a \\
C0\_triv (scale reference) & 12,719 & 0.986 & n/a & 1,200 & 0.995 & n/a & 1,920 & 0.984 & n/a \\
C1\_sa (superadditive) & 4,220 & 0.471 & 6,579 & 94 & 0.372 & 827 & 844 & 0.396 & 886 \\
C2\_cvx (supermodular) & 2,869 & 0.480 & 6,651 & 34 & 0.471 & 854 & 678 & 0.358 & 886 \\
C3\_pos (positive dividends) & 0 & n/a & 11,603 & 0 & n/a & 1,094 & 0 & n/a & 1,660 \\
C4\_mono (monotone) & 1,870 & 0.377 & 8,749 & 97 & 0.165 & 901 & 283 & 0.371 & 1,209 \\
\bottomrule
\end{tabular*}
\par\smallskip
\noindent\begin{minipage}{\textwidth}
\noindent\footnotesize\itshape\justifying Notes. A problem pools the observation groups of a stratum that share their unknown coalitions, known risks and box. G2a and G2b are frozen hash samples; G1 is a complete enumeration.
\end{minipage}
\end{table*}

Applicability and infeasibility in Table~\ref{tab:completion} follow the definitions in Section~\ref{sec:design}. The proportion $p_c$ is the share of applicable problems in which realizability narrows the comparator's share diameter by at least 0.05 total variation. K2 fires when $p_c<1/2$ or fewer than 30 problems are applicable. A problem counted as neither applicable nor infeasible has a realizable risk vector outside the class or no defined share. For C3\_pos, every feasible problem has such a vector, so this comparator is never applicable.

Beyond the small gain, the completion classes in Table~\ref{tab:completion} fail for a more basic reason. In the orientation of the protocol, the superadditive, supermodular, positive-dividend and monotone classes were infeasible on 52\% to 91\% of the G1 problems, 69\% to 91\% of the G2a problems and 46\% to 86\% of the G2b problems. The infeasibility arises because the centered risk games that rule lists generate are signed and often violate these structural assumptions. The enumerated G1 census had already shown, for uniform weights and the initial-policy predictions, that 16,132 of its 20,000 centered risk games violate superadditivity, and a post hoc check of the same games found all 20,000 subadditive for every G1 weight vector under the initial-policy predictions, the property usually assumed for cost games. Infeasibility largely persisted without the box. Every problem received an exact certificate of extendability or non-extendability, none remained uncertified, and the non-extendable problems numbered 6,543 to 11,585 in G1, 820 to 1,089 in G2a and 882 to 1,658 in G2b across the four classes.

\begin{figure}[tb]
\centering
\includegraphics[width=\columnwidth]{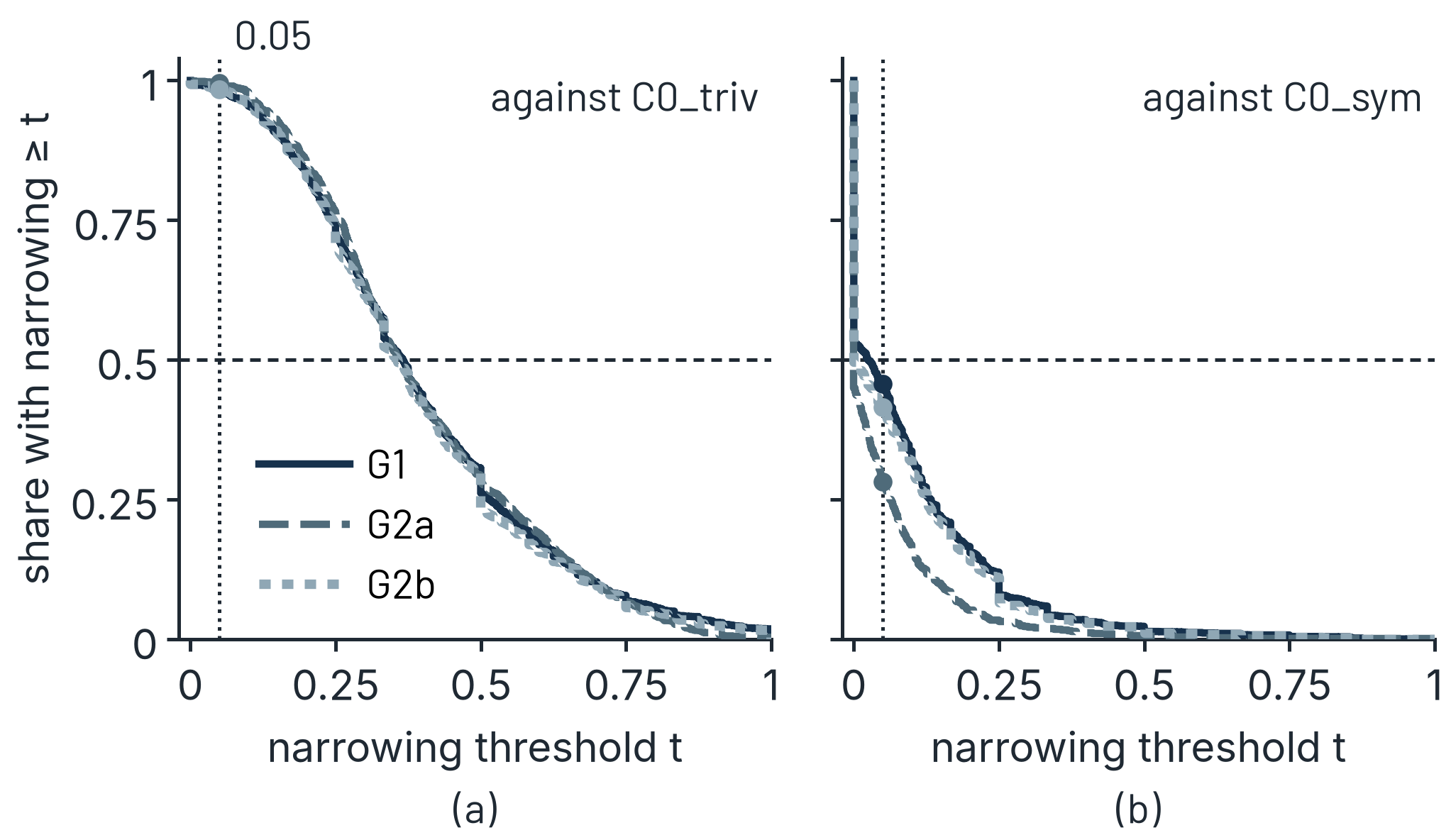}
\caption{Share of comparator problems narrowed by at least $t$.}
\label{fig:completion}
\end{figure}

First-match information itself was highly informative, and~Fig.~\ref{fig:completion} shows how it divides between the cellwise box and exact realizability. Against the scale reference C0\_triv in~Fig.~\ref{fig:completion}(a), realizability narrowed the share bounds materially in 98.4\% to 99.5\% of the problems. Against the cellwise box in~Fig.~\ref{fig:completion}(b), most problems were narrowed by little or nothing, and every curve falls below one half before the materiality threshold of 0.05.

The box therefore captured most of the first-match information, and exact realizability added a material narrowing beyond it in fewer than half of the problems. The linear-programming route reproduced 76,314 exact G1 values with zero differences, and independent verifiers agreed with every count in all three grammars.

\subsection{Benchmark Verdicts with Stronger Learners}

The controlled benchmark confirmed the PTED failure and extended it to two stronger learners, as Table~\ref{tab:cpmb-gates} shows. PTED's Family B policy-median TV of 0.1332 met the point threshold, but its upper bootstrap bound of 0.2406 and its paired median improvement of 0.0755 failed, although its paired superiority over the frozen baseline gave $p=0.00427$. On the prospective Family C geometry, PTED failed five gates, with a policy-median TV of 0.2456 against 0.3130 for the strongest frozen allocator. The control and covariate-shift rows are computed from the common signal extractor, not from the share estimator, so they are the same for PTED and the two learners. The 72 control units share 24 policies, and the locked Wilson bound treats them as independent; with no positive among the 24 policies, the policy-level upper bound is 0.138, above the locked 0.10 in every column, which changes no verdict, because every estimator already fails another gate.

\begin{table*}[t]
\centering
\caption{Locked attribution gates for PTED and two matched tree-ensemble learners on held-out benchmark families.}
\label{tab:cpmb-gates}
\footnotesize
\setlength{\tabcolsep}{3pt}
\begin{tabular*}{\textwidth}{@{\extracolsep{\fill}}>{\raggedright\arraybackslash}p{4.50cm}>{\raggedright\arraybackslash}p{2.30cm}rrrrrr@{}}
\toprule
 & & \multicolumn{2}{c}{PTED} & \multicolumn{2}{c}{Gradient boosting} & \multicolumn{2}{c}{Random forest} \\
Criterion & Locked threshold & B & C & B & C & B & C \\
\midrule
Policy-median TV & $\leq 0.150$ & 0.1332 & \textbf{0.2456} & 0.1401 & \textbf{0.1959} & \textbf{0.1631} & \textbf{0.2367} \\
Upper 95\% policy-bootstrap TV & $\leq 0.200$ & \textbf{0.2406} & \textbf{0.3209} & 0.1931 & \textbf{0.2945} & \textbf{0.2369} & \textbf{0.3066} \\
Paired median TV improvement & $\geq 0.100$ & \textbf{0.0755} & \textbf{0.0462} & \textbf{0.0964} & \textbf{0.0750} & \textbf{0.0675} & \textbf{0.0548} \\
Paired superiority, one-sided $p$ & $<0.05$ & 0.00427 & \textbf{0.35683} & 0.00028 & 0.02569 & 0.00006 & \textbf{0.05318} \\
Alias rerandomization degradation & $\leq 0.050$ & $<10^{-15}$ & 0.0000 & 0.0000 & 0.0000 & 0.0000 & 0.0000 \\
Evaluation family minus Family A & $\leq 0.070$ & $-0.0225$ & \textbf{0.0899} & 0.0280 & \textbf{0.0838} & 0.0440 & \textbf{0.1176} \\
Control positives; Wilson upper bound & $\leq 0.05$; $<0.10$ & 0/72; 0.0507 & 0/72; 0.0507 & 0/72; 0.0507 & 0/72; 0.0507 & 0/72; 0.0507 & 0/72; 0.0507 \\
Covariate-shift attribution ratio & $\leq 0.100$ & 0.0000 & 0.0001 & 0.0000 & 0.0001 & 0.0000 & 0.0001 \\
\bottomrule
\end{tabular*}
\par\smallskip
\noindent\begin{minipage}{\textwidth}
\noindent\footnotesize\itshape\justifying Notes. TV is the total-variation distance between estimated and oracle shares, summarized over 24 policies per family. The strongest frozen allocator has a policy-median TV of 0.2463 in Family B and 0.3130 in Family C. Bold entries fail.
\end{minipage}
\end{table*}

Neither learner in Table~\ref{tab:cpmb-gates} passed every gate in either family, so K4 did not fire. The information-limit reading of the PTED failure is therefore not withdrawn for these learners under this budget, but the experiment does not establish it either, and whether the aggregate signatures carry enough information for the locked fidelity remains open. Both learners passed their development gate on Family A, with leave-one-policy-out median TVs of 0.1121 and 0.1191, and both reproduced identical outputs when rerun. The closest case was gradient boosting on Family B, which met eight of nine gate conditions and missed only the paired median improvement, at 0.0964 against the locked 0.10. On Family C both learners failed four or five gates, including the cross-family degradation gate. The PTED verdicts are unchanged.

\begin{figure}[tb]
\centering
\includegraphics[width=\columnwidth]{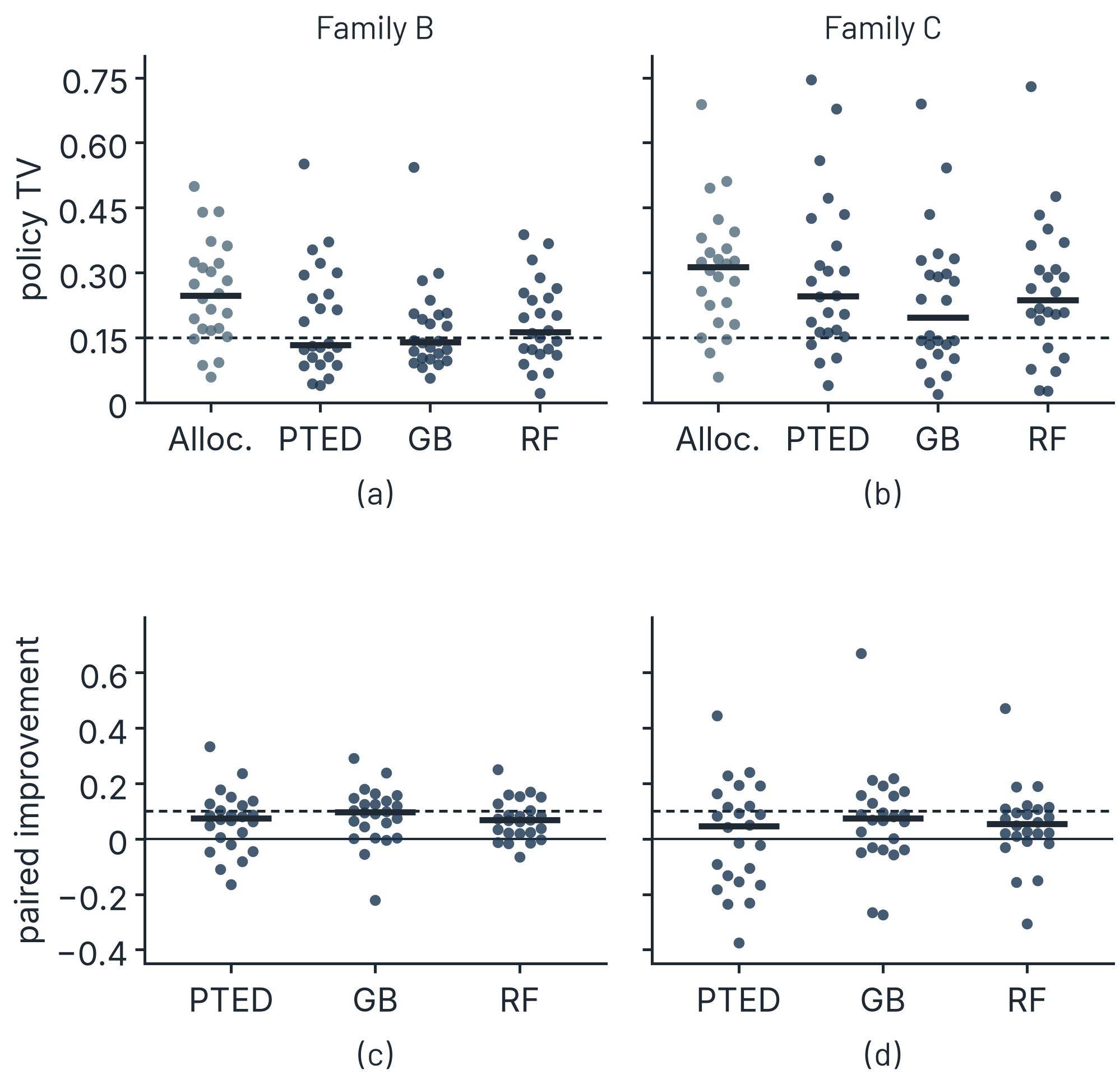}
\caption{Policy TVs and paired improvements in Families B and C.}
\label{fig:benchmark}
\end{figure}

The policy-level errors behind these medians vary widely, as~Fig.~\ref{fig:benchmark} shows. The figure labels the strongest frozen allocator, gradient boosting and random forest as Alloc., GB and RF, marks the medians with short horizontal bars and draws the locked thresholds as dashed lines. In~Fig.~\ref{fig:benchmark}(a) and~(b), every estimator has policies on both sides of the 0.15 threshold in both families, and the medians of all three estimators lie below that of the strongest frozen allocator. In~Fig.~\ref{fig:benchmark}(c) and~(d), most policies improve on the allocator, yet every median improvement stays below the required 0.10, including the near miss of gradient boosting on Family B, and each estimator also has policies that the allocator attributes better.

Two comparisons that the frozen PTED evaluations, which preceded the protocols of this study, did not report are disclosed here without changing any verdict. In Family C the uniform allocator, with a policy-median TV of 0.3068, was stronger than the locked strongest allocator, and PTED's paired median improvement over it was 0.0511, also below the required 0.10. In the secondary condition with stable aliases, an allocator that uses context novelty alone reached a policy-median TV of 0.1987 in Family C, below PTED's 0.2456, whereas PTED remained better in Family B, at 0.1332 against 0.2144.

\subsection{Eclipse Bridge}

\begin{figure}[tb]
\centering
\includegraphics[width=\columnwidth]{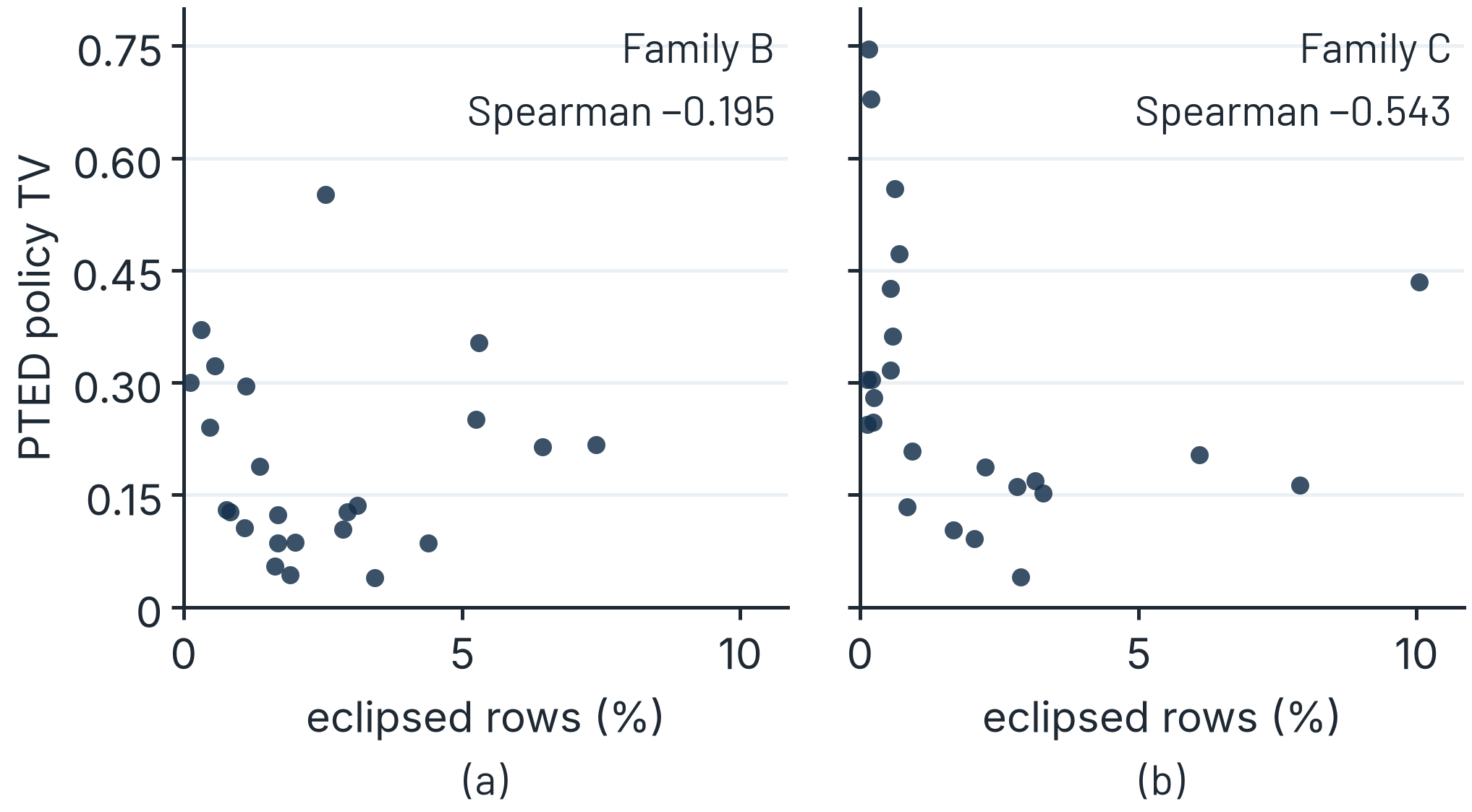}
\caption{Eclipsed-row share and PTED policy TV for each policy.}
\label{fig:eclipse}
\end{figure}

The prespecified bridge analysis did not show the predicted positive association between rule overlap and PTED's error. The mean within-family Spearman correlation between a policy's eclipsed-row share and PTED's policy TV was $-0.369$ (Family B $-0.195$, Family C $-0.543$), with a policy-cluster bootstrap interval from $-0.595$ to $-0.076$ and a one-sided permutation $p$ of 0.994 for a positive association, so K5 fired. The 24 policies of Family B in~Fig.~\ref{fig:eclipse}(a) and of Family C in~(b) show no rise of PTED's error with the eclipsed-row share.

Within intensity cells, the exploratory test gave $p=0.985$, and all 24 policies of each family were eligible. Rescoring PTED against the oracle without the eclipsed rows did not lower its error; the median difference between the full and the overlap-excluded TV was $-0.053$, $-0.025$ and $-0.049$ in Families A, B and C. Under the locked reading of K5, this result shows only that no bridge between rule overlap and the benchmark failure is established; it does not bear on the characterization or on the Family B and C verdicts.

\section{Discussion}
\label{sec:discussion}

Within the characterized setting, the limit of endpoint-log attribution lies in the observation channel of first-match policies rather than in any estimator. A coalition risk can stay unidentified only where a rule version that the coalition's policy uses is hidden at the endpoints, either because a higher-priority rule wins at a cell where the version would decide, or because the version decides cells with an action that no endpoint reveals. When the grammar realizes every assignment that the evaluator leaves open, an open channel is also sufficient for non-identification, while exposure without a channel, through loss invariance or a constant loss profile, leaves the risk identified.

Identifiability results for interventional Shapley values assume a causal graph and a positive observational distribution~\cite{jung2022doInterventions,witter2026exactDoShapley}. If the mutation indicators are taken as variables of such a model, an endpoint log observes them only with every mutation absent or every mutation present, so their distribution puts no mass on any intermediate coalition and the positivity that these results assume fails by construction. The characterization instead gives a condition under which the deterministic first-match channel still fixes a coalition value, and the condition is exact when the grammar realizes every assignment that the evaluator leaves open. The result therefore separates two questions, whether an estimator is accurate and whether the observation permits any accurate estimator.

Because every coalition whose risk is missing has an open channel, the same structure also points to a measurement remedy. Measuring the risks of the exposed coalitions resolves every share, and in the known grammar two intermediate risks suffice where no single risk does. Such measurements are interventions on the policy, not additional log records, and they resemble the active probing that test-packet generation performs on configured rules~\cite{zeng2012atpg} and the isolation of failure-inducing changes through partial configurations in delta debugging~\cite{zeller1999yesterday} more than passive log analysis. When both rule sets are available, every coalition policy can be built and evaluated directly, and change-impact analysis computes the exact impact of each rule change~\cite{refLiu2012ChangeImpact}, which makes the question moot. The characterization is therefore most useful where configuration histories are missing, as in log-based forensics~\cite{xiang2019pdiff}, and the change was committed at once; there, its non-identification results tell an auditor which attributions the logs cannot support even with full knowledge of the change grammar, and, given that knowledge, the characterization names the intermediate measurements that would support them.

For an auditor, the characterization yields a procedure that needs no intermediate policy. From the endpoint log, the grammar specification, the traffic weights and the model's predictions, the evaluator returns the identified coalition risks, an interval for every other risk and the rank flag of $\Gamma(o)$, and Proposition~\ref{prop:main} states what each output guarantees. The procedure applies where an auditor holds the endpoint logs and a change record of the edit kinds and ranks but not the rule bases, a setting that this study does not document in practice; with both rule bases the risks can be computed directly. It inherits the grammar as an assumption, and a misspecified grammar can make the evaluator unsound, as the interval rule added to G2c shows. Its intervals are valid bounds that need not be sharp, and outside K-complete grammars a risk with an open channel can still be identified. The resolving measurements must be taken by whoever holds the rule versions, for example by replaying subsets of the recorded edits offline on recorded traffic.

An identified Shapley vector certifies identified risks only when $\Gamma(o)$ has full column rank. In a rank-deficient observation, of which the census found more than a million in G2a alone, unidentified risks may cancel in $\phi$, so a report should carry the risk intervals alongside the values and the shares. The proof of part (a) uses only the soundness of $K$, so its brackets remain valid for a coarser log as long as $K$ records only facts that every world compatible with that log satisfies. Such a knowledge base carries fewer facts, and the census did not measure how much the intervals then widen.

Matched completion baselines qualify what the characterization contributes, because they compare its intervals with the bounds that generic completion classes give. In G1, G2a and G2b, where the rule-coupled interval equals the cellwise box, the box that the evaluator computes already captured most of the information in the first-match structure at the level of share total variation. Realizability narrowed the scale reference in nearly every problem but added a material narrowing beyond the box in fewer than half of the problems under the locked unit. The claim that grammar realizability sharpens attribution bounds is therefore not supported, although the G1 share exceeds one half, at 50.7\%, when observation groups are weighted equally.

Completion classes raise a separate problem, because their structural assumptions often fail on the games that rule lists generate. Superadditive, supermodular, positive-dividend and monotone completions are standard tools for incomplete games~\cite{masuya2016partially,uradnik2024optimismBias,cerny2024positivity,cerny2024playerCentered}, yet in the orientation that the protocol fixed they were infeasible for 46\% to 91\% of the analyzed problems, because the centered risk games are signed and interacting while these classes are usually stated for gains. The certificates of Section~\ref{sec:results} establish these class violations for four classes and three grammars, and the opposite orientation was not tested. Applying completion bounds to security attribution therefore requires an explicit check of their class assumptions and of the orientation of the game; the cellwise box assumes no completion class, whereas compatible-model bounds~\cite{lee2026improvingCausal} were not evaluated here.

The benchmark results show that the attribution failure on aggregate log signatures is not specific to PTED. PTED failed the locked gates in both held-out families, and two tree ensembles tuned within a locked budget on the same signatures failed as well. Because the tuning grid was bounded and locked, the result does not show that no log-only learner could pass, and the closest case, gradient boosting on Family B, missed only the material-improvement gate, by 0.0036. The bridge analysis did not show that the benchmark failure grows with rule overlap, and the observed within-family association was negative. The census and the benchmark therefore remain separate evidence. The census establishes what complete endpoint observations can identify in the enumerated grammars, while the benchmark establishes that the tested log-only estimators do not reach the locked fidelity on aggregate signatures, without identifying why.

Enterprise logs of the kind analyzed in Section~\ref{sec:case} lie outside the characterized setting, which assumes the most informative endpoint log with complete cells, noise-free actions and stable rule identities. The enterprise export lacked a rule identifier in 90.5\% of its records and held a single policy state. Non-identification is monotone in the observation, because coarsening an observation can only merge groups of compatible worlds; every coalition risk that the complete log leaves open therefore stays open in any coarser log, while identification under the complete log does not carry over. The audit's strong within-window reconstruction and weaker chronological and context transfer follow the familiar pattern of security machine learning~\cite{refArp2022,refPendlebury2019,refDhooge2022}, and they say nothing about attribution, which requires the separate evidence reported here.

Two of the four locked kill criteria of the tests fired, and their outcomes define the boundary of the contribution as much as the confirmations do. A fifth criterion, K1, would have fired had a full-text check of the prior literature found a study with the same contribution; it was checked before the runs and did not fire. K3 did not fire in any grammar and K4 did not fire for either learner, while K2 removed the realizability-gain claim against the cellwise box and every completion class and K5 removed the eclipse bridge. Both negative outcomes are reported without rescue analyses, so the remaining contribution is narrower than the one the study was designed to test and rests on tests whose failure conditions were fixed in advance.

Within its model, the characterization rests on grammars that are small, stateless and synthetic and contain no unchanged rule besides the default, on commuting single-slot edits without rule reordering or multi-rule changes, on the 0-1 disagreement of a fixed model, and on complete, noise-free logs. Network address translation, connection state, sampling and identifier loss remain untested. Strict tightening of the interval, cross-cell balancing of equal prediction masses and the exactness of Proposition~\ref{prop:main}(b) were exercised only in G2c, an unconstrained-region grammar, while the interval grammars are not K-complete and show a measured converse gap. Shares normalize absolute contributions, so they describe the magnitude of each mutation's contribution and not its direction, which only the signed values carry, and Shapley values average contributions over intermediate policies that may never be deployed, as the witness pair shows. Attributions to edits are not findings of responsibility for the administrators who made them, and non-identified shares should not be used for that purpose.

The empirical evidence carries limits of its own, because two of its analyses reuse known outcomes and the enterprise case covers a single device. G1 reproduces an earlier census whose outcomes were known, and the bridge analysis reuses benchmark outcomes that had already been observed. The G2 completion statements are restricted to frozen hash samples, the benchmark generators are calibrated only on aggregates, and Family C was designed after the Family B outcome. The enterprise evidence covers one policy state and one observation window, although drift over longer periods is known to degrade intrusion detectors~\cite{refFathima2025Drift}. External validity therefore requires larger and stateful grammars, real versioned policies, whose rule files provenance-based tools already combine with logs~\cite{farooq2026wallprov}, and measured intermediate risks.

\section{Conclusion}
\label{sec:conclusion}

This paper characterized what complete endpoint logs of a first-match firewall can identify about the attribution of a fixed model's error change to commuting rule mutations. Predictions frozen before the census held in three larger grammars with zero violations of every prespecified census criterion, while every negative control produced violations and an independent verifier agreed. Exact realizability added a material narrowing beyond the cellwise box in fewer than half of the analyzed problems under the locked unit, and standard completion classes applied to the centered risk game were often infeasible. Two stronger log-only learners failed the benchmark's locked gates as the original estimator did, without a demonstrated link to rule overlap.

The practical benefit lies with auditors who hold the endpoint logs and a change record but not the rule bases. For them, a symbolic evaluator that needs no intermediate policy brackets every coalition risk through a status channel and an action channel and identifies the risk when neither channel is open. It also locates non-identification exactly in grammars that realize every open assignment and checks the rank condition under which the Shapley values are identified exactly when every coalition risk is. Its outputs and the intermediate measurements that would resolve the remaining risks let a report separate the attributions that the logs support from those they cannot.

Future work should extend the characterization to stateful policies, rule reordering and multi-rule edits, and to logs with sampling and identifier loss, where it bounds what any estimator can attribute. Measuring the resolving intermediate risks in controlled replays of real versioned policies would test whether the remedy is practical, and applying the evaluator to recorded policy histories would show how often the exposed coalitions arise in operational rule bases.

\section*{Supplementary material}

The Supplementary Material, provided as one PDF file, reports the complete protocol of the enterprise audit summarized in Section~\ref{sec:case}, its results in 13 tables and 8 figures and the limits of that evidence, and it specifies the log-only estimators and learners of the benchmark.

\section*{CRediT authorship contribution statement}

\textbf{{\"O}zkan Canay}: Conceptualization, Methodology, Software, Visualization, Formal analysis, Investigation, Writing -- original draft, Writing -- review \& editing. \textbf{Cem {\"O}zkurt}: Methodology, Validation, Supervision, Writing -- review \& editing. \textbf{Fatmir Garri}: Data curation, Software, Investigation, Writing -- review \& editing.

\section*{Data availability}

Code, configurations, frozen prediction tables, aggregate census, completion and benchmark outputs, and verification reports are available at \url{https://github.com/canay/threat-xai-action}, together with the code, aggregate results and a privacy-safe sample of the enterprise audit. The Supplementary Material lists the SHA-256 digests of the frozen benchmark code, configurations and environment locks. Full processed event-level enterprise data require a reasonable request to the corresponding author, institutional approval and a data-use agreement. Raw exports and event-level review queues are not redistributed.

\section*{Conflicts of interest}

The authors declare that there is no conflict of interest regarding the publication of this article.

\section*{Funding statement}

This research received no specific grant from any funding agency in the public, commercial, or not-for-profit sectors.

\section*{Ethics}

The enterprise case and the aggregate calibration of the benchmark generators used device-generated operational firewall logs collected with institutional permission and used under an institutional data-use agreement. Neither involved human participants or required human-subjects ethics review under the applicable institutional policy. The organization identity, exact topology, security policy names and raw event-level data are withheld under the agreement, and event-level source and destination Internet Protocol (IP) addresses are excluded from the predictors. The grammars and the benchmark use synthetic policies only.

\section*{Acknowledgments}

OpenAI ChatGPT Codex and Anthropic Claude Code assisted with research-code development and debugging, analysis and reporting, independent review, English translation, language refinement, and LaTeX/source checks. The authors retain responsibility for the study design, the proofs, source verification, interpretation, and the final manuscript.

\FloatBarrier
\bibliographystyle{IEEEtranN}
\bibliography{references}

\end{document}